\documentclass[reprint,amsmath,amssymb,aps,prl]{revtex4-2}
\usepackage{graphicx,dcolumn,bm}
\usepackage{xcolor,booktabs,multirow,enumitem}
\begin{document}

\makeatletter
\let\OriginalHangSection\@hangfrom@section
\let\OriginalSectionFormat\@sectioncntformat
\let\OriginalSectionResets\cl@section
\let\OriginalSectionNumber\thesection
\let\OriginalSubsectionNumber\thesubsection
\makeatother

\title{Large Anomalous Hall Response with Pronounced Thickness Dependence in EuTi$_3$Bi$_4$}
\author{
Jiahao Chen$^{1}$,
Bocheng Yu$^{2}$,
Mingxiang Pan$^{3}$,
Jianjun Cao$^{1}$,
Qingchen Duan$^{4}$,
Ruidan Zhong$^{5,4}$,
Huaqing Huang$^{3,6,7}$,
Tian Shang$^{2,8}$,
Tian Liang$^{1,9,*}$
}

\affiliation{$^1$State Key Laboratory of Low Dimensional Quantum Physics, Department of Physics, Tsinghua University, Beijing 100084, China}
\affiliation{$^2$School of Physics, East China Normal University, Shanghai 200241, China}
\affiliation{$^3$School of Physics, Peking University, Beijing 100871, China}
\affiliation{$^4$Tsung-Dao Lee Institute, Shanghai Jiao Tong University, Shanghai 201210, China}
\affiliation{$^5$School of Physics and Astronomy, Shanghai Jiao Tong University, Shanghai 200240, China}
\affiliation{$^6$Collaborative Innovation Center of Quantum Matter, Beijing 100871, China}
\affiliation{$^7$Center for High Energy Physics, Peking University, Beijing 100871, China}
\affiliation{$^8$Key Laboratory of Polar Materials and Devices (MOE), East China Normal University, Shanghai 200241, China}
\affiliation{$^9$Frontier Science Center for Quantum Information, Beijing 100084, China}
\email{tliang@mail.tsinghua.edu.cn}
\date{October 13, 2026}

\begin{abstract}
In the layered magnetic kagome metal EuTi$_3$Bi$_4$, we report a pronounced anomalous Hall response whose strength is sensitive to sample thickness. Exfoliated thin flakes exhibit a giant Hall angle approaching $\tan\theta_H \sim 0.42$---roughly an order of magnitude greater than that of their bulk counterparts, pointing to an intrinsic Berry curvature origin. Systematic measurements across a wide range of thicknesses unveil a $1/t$ contribution to both the longitudinal and Hall conductivities, signaling a substantial surface transport channel. By directly comparing transport and magnetic measurements on nearly thickness-matched specimens, we find that the anomalous Hall effect bears no relation to magnetization, supporting its unconventional origin. First-principles calculations yield a bulk Hall conductivity considerably smaller than the experimentally observed anomalous Hall effect, further supporting a surface-derived mechanism. Together, these findings establish EuTi$_3$Bi$_4$ as a compelling platform for exploring large, thickness-dependent intrinsic Hall transport and effective surface electronic contributions in magnetic kagome materials.
\end{abstract}
\maketitle

\section{Introduction}

The anomalous Hall effect (AHE) in magnetic materials is a cornerstone of condensed matter physics, traditionally understood through mechanisms that scale with magnetization\cite{PRL_AHE,RMP_AHE_Review}. In this conventional picture, the anomalous Hall resistivity follows $\rho_{yx}^{\rm AHE} = R_s M$, where $R_s$ is the anomalous Hall coefficient and $M$ the macroscopic magnetization. However, the modern understanding has revealed that the AHE fundamentally reflects the Berry curvature of electronic bands, which can produce Hall signals that deviate substantially from magnetization scaling. This has motivated the search for materials where intrinsic Berry-curvature contributions dominate the Hall response, independent of the magnetization profile\cite{RMP_Berry}.

Layered magnetic and topological materials offer a natural platform for exploring anomalous transverse transport and its evolution with dimensionality~\cite{AHE_CsVSb2,ANE_CsVSb,FGT_AHE_Layer1,FGT_AHE_LAYER,PRB_FGT_Layer,PRB_AHE_LAYER_FeSb,MnPSe3_AVHE_LAYER,NC_QSH_Layer,MnPS3_LAYER_AHE,MnPS3_LAYER_THE,Alt_AHE_MnSi}. In particular, striking thickness-dependent phenomena have been reported in layered magnetic systems such as Fe$_3$GeTe$_2$ and MnBi$_2$Te$_4$~\cite{Fei2018_FGT_2D,Zhao2021_MnBi2Te4_AHE}. In Fe$_3$GeTe$_2$, the anomalous Hall effect is enhanced and a crossover from three-dimensional to two-dimensional Ising ferromagnetism emerges as the film thickness is reduced to a few hundred nanometers or less, whereas MnBi$_2$Te$_4$ thin films just several nanometers thick exhibit a pronounced even--odd layer dependence of the anomalous Hall response in the antiferromagnetic state. To date, however, no thickness dependence of the anomalous Hall effect scaling as $1/t$ has been observed in a strongly interacting system such as a kagome metal where t represents sample thickness.

Here we investigate EuTi$_3$Bi$_4$, a layered magnetic kagome metal composed of slightly distorted Ti kagome networks and quasi-one-dimensional Eu atomic chains\cite{ETB1,ETB2,ETB3,ETB4,ETB5}. Exfoliated thin flakes exhibit a large Hall angle reaching $\tan\theta_H\sim0.42$, directly pointing toward the intrinsic Berry curvature origin. Systematic transport measurements spanning thicknesses from several micrometers to several hundred micrometers reveal an approximately $1/t$ dependence of both the longitudinal and Hall conductivities, consistent with a substantial surface transport contribution. Complementary thickness-resolved magnetization measurements show that the magnetic transition temperature $T_m$ remains nearly unchanged, whereas the characteristic field scale of the magnetization process evolves strongly with thickness. By directly comparing transport and magnetic measurements on nearly thickness-matched samples, the anomalous Hall effect is found to bear no relation to magnetization, supporting its unconventional origin. Notably, the thickness dependence in EuTi$_3$Bi$_4$ extends from the micrometer to the submillimeter regime, providing a broad experimental window for separating thickness-dependent transport from concomitant changes in magnetism. First-principles calculations yield a bulk anomalous Hall conductivity considerably smaller than the experimentally observed anomalous Hall effect, further supporting a surface-derived mechanism. Together, these findings establish EuTi$_3$Bi$_4$ as a compelling platform for exploring large, thickness-dependent intrinsic Hall transport and effective surface electronic contributions in magnetic kagome materials.

\section{Results and Discussion}

\subsection{Crystal structure and basic characterization}

EuTi$_3$Bi$_4$ crystallizes in a centrosymmetric orthorhombic structure with a space group Fmmm (No.~69). As illustrated in Fig.~\ref{fig1}(c), the crystal structure contains slightly distorted Ti kagome networks together with Eu atomic chains, giving rise to a layered crystal architecture. The corresponding three-dimensional Brillouin zone and the surface-projected high-symmetry points are shown in Fig.~\ref{fig1}(d). The sharp Laue diffraction spots and their agreement with the simulated pattern [Fig.~\ref{fig1}(b)] confirm the high crystalline quality and well-defined orientation of the single crystals. Additional X-ray diffraction and energy-dispersive X-ray spectroscopy measurements are provided in the Supplemental Material\cite{SM}.

The zero-field longitudinal resistivity $\rho_{xx}(T)$ shown in Fig.~\ref{fig1}(a) exhibits metallic behavior over the measured temperature range. Upon cooling, a clear anomaly develops near 11~K. As discussed below, this temperature coincides with the magnetic transition identified independently from the magnetization measurements. We therefore denote the corresponding magnetic transition temperature as $T_m$ throughout this work. The inset of Fig.~\ref{fig1}(a) shows the characteristic platelet-like morphology of the EuTi$_3$Bi$_4$ single crystals.

\subsection{Thickness-dependent anomalous Hall response, thickness scaling and effective surface contribution}

The central result of this manuscript is the observation of a giant, surface-dominated intrinsic Hall response in exfoliated EuTi$_3$Bi$_4$ thin flakes, which is revealed by investigating the evolution of the Hall response with sample thickness. Figure~\ref{fig2}(a) shows the magnetic-field dependence of the Hall conductivity $\sigma_{xy}$ at 1.8~K for samples with thicknesses $t=6.5$, 12, 46, 280, and 580~$\mu$m. A pronounced and systematic enhancement of $\sigma_{xy}$ is observed as the sample thickness is reduced. The corresponding Hall angle, $\tan\theta_H=\sigma_{xy}/\sigma_{xx}$ reaches a maximum value of approximately 0.42 in the thinnest sample as shown in Figure~\ref{fig2}(d), directly pointing toward the intrinsic Berry curvature origin. As shown in the Figs. S2, S3 of SI, the longitudinal conductivity $\sigma_{xx}$ shows only weak field dependence, while the Hall conductivity $\sigma_{xy}$ develops a pronounced response at low temperatures, increasing rapidly at low fields and continuing to evolve and saturate over several tesla. The profile of $\sigma_{xy}$ rules out a simple Drude-type multi-carrier response, whose characteristic behavior includes a resonant peak and damping.

The value of Hall angle for thinnest sample is approximately an order of magnitude larger than that found in the bulk-dominated regime (see SI for more information). The thickness dependence persists over a broad temperature range. As shown in Fig.~\ref{fig2}(b), the magnitude of $\sigma_{xy}$ at $\mu_0H=8$~T remains systematically larger in thinner samples.

The strong thickness dependence naturally suggests that surface transport contributions whose relative weight increases upon reducing the sample thickness might play an important role. However, qualitative enhancement of the anomalous Hall effect as a function of sample thickness alone does not uniquely identify the surface origin. 

We therefore next examine the quantitative conductivity scaling as functions of inverse sample thickness. For a phenomenological parallel-channel description consisting of a thickness-independent bulk conductivity and a surface contribution, the measured conductivity can be written as
\begin{equation}
\sigma_{ij}(t)
=
\sigma_{ij}^{\rm bulk}
+
\frac{\sigma_{ij}^{s}}{t},
\end{equation}
where $\sigma_{ij}^{s}$ represents surface contribution. Rather than assuming that the thickest sample represents an ideal bulk limit, we use the 580-$\mu$m sample as a bulk-dominated experimental reference and analyze
\begin{equation}
\sigma_{ij}(t)-\sigma_{ij}(t_{\rm ref})
=
\sigma_{ij}^{s}
\left(
\frac{1}{t}-\frac{1}{t_{\rm ref}}
\right),
\end{equation}
with $t_{\rm ref}=580~\mu$m. The derivation and additional details of this scaling procedure are provided in the Supplemental Material.

Figure \ref{fig2}(b) shows $\sigma_{xy}$ at $\mu_0H=8$~T as functions of $1/t$ at selected temperatures (for $\sigma_{xx}$, see SI). $\sigma_{xy}$ exhibits an approximately linear dependence on inverse thickness over the investigated range, while the same systematic evolution is also evident on logarithmic axes. The slopes yield the surface contribution $\sigma_{xy}^{s}$,
whose temperature dependence is summarized in
Fig.~\ref{fig2}(c). The corresponding surface Hall angle,
\begin{equation}
\tan\theta_H^{s}
=
\frac{\sigma_{xy}^{s}}{\sigma_{xx}^{s}},
\end{equation}
is shown in Fig.~\ref{fig2}(d).

The approximately $1/t$ scaling provides a quantitative description of the strong thickness dependence observed in Fig.~\ref{fig2} and indicates that a substantial part of the transport can be represented by surface contribution whose relative importance increases as the sample is thinned. 

\subsection{Thickness-dependent magnetic response, comparison between Hall response and magnetization}

Having experimentally established significant surface contribution to the anomalous Hall effect, we investigate the thickness dependence of the magnetization and its relation to the surface Hall effect. For this purpose, we performed systematic magnetization measurements on samples with different thicknesses. 

Interestingly, the field dependence of the magnetization exhibits a pronounced thickness dependence. Figures~\ref{fig3}(a),(c) compare $M(H)$ at 2~K and 20~K for samples with thicknesses from 8 to 370~$\mu$m. Although the high-field magnetization remains of the same order and approaches the expected value of Eu magnetic moment, the field range over which the magnetization evolves changes substantially with thickness.

To examine directly the relation between the Hall response and magnetization, we compare transport and magnetic measurements on samples with closely matched thicknesses. Figures~\ref{fig3}(b),(d) compare the normalized Hall conductivity, $\sigma_{xy}(H)/\sigma_{xy}(7~{\rm T})$, of the 6.5-$\mu$m transport sample with the normalized magnetization, $M(H)/M(7~{\rm T})$, of the 8-$\mu$m sample used for magnetization measurement. Normalizing both quantities to their respective values at 7~T allows us to compare their field evolution independently of their absolute magnitudes.

At the lowest temperature, the two normalized responses show nominally similar field dependence [Fig.~\ref{fig3}(b)], consistent with a closer correspondence between the Hall response and magnetization in this regime. The correspondence, however, becomes significantly weaker with increasing temperature, as shown clearly at 20~K [Fig.~\ref{fig3}(d)]. The normalized Hall conductivity and magnetization evolve completely differently as a function of magnetic field, demonstrating that a simple proportional relation between $\sigma_{xy}(H)$ and $M(H)$ does not hold for EuTi$_3$Bi$_4$ kagome system, supporting the unconventional origin of the surface anomalous Hall effect.

\subsection{First principle calculation of the bulk state}

To further explore the origin of the large surface Hall response, we performed first-principles calculations for both ferromagnetic and antiferromagnetic configurations of the bulk state. The calculated electronic band structures are shown in Figs.~\ref{fig4}(a) and \ref{fig4}(b), respectively. For the ferromagnetic reference configuration, the intrinsic Hall conductivity was evaluated from the Wannier-based electronic structure. As shown in Fig.~\ref{fig4}(c), the calculated anomalous Hall conductivity remains finite over a range of chemical potential around the Fermi level, demonstrating that the bulk electronic structure can support an intrinsic Berry-curvature contribution to the Hall response.

The magnitude of the calculated bulk intrinsic Hall conductivity, however, is substantially smaller than the experimentally observed response in the thin samples. This discrepancy further indicates that the large Hall response observed experimentally in EuTi$_3$Bi$_4$ kagome system originates from the surface, not from the bulk. 

As shown in the supplement, we further examined the (001) slab electronic structure in the ferromagnetic reference configuration. The calculated slab band structure along X--$\Gamma$--Y--S [Fig. S14] contains states with enhanced spectral weight on the upper and lower surfaces. The corresponding upper-surface spectral function further reveals finite surface spectral weight near the Fermi level. These calculations demonstrate the presence of surface-weighted electronic states distinct from the bulk electronic structure.

We emphasize that the present calculations do not determine whether these specific surface-weighted states are responsible for the experimentally observed Hall response, nor do they provide a quantitative microscopic explanation for the large surface contribution extracted from the thickness scaling. Instead, the slab calculations establish that EuTi$_3$Bi$_4$ possesses surface electronic structure, providing a possible electronic environment for the strong thickness-dependent Hall transport observed experimentally.

\section{Conclusion}

In summary, we have observed a large and strongly thickness-dependent anomalous Hall response in the layered magnetic kagome metal EuTi$_3$Bi$_4$, with the Hall angle reaching approximately $\tan\theta_H\sim0.42$ in the thinnest samples, directly pointing toward the intrinsic Berry curvature origin. Systematic thickness-dependent measurements reveal an approximately $1/t$ contribution to both the longitudinal and Hall conductivities, indicating a substantial surface contribution. Thickness-resolved magnetization measurements show that the magnetic transition temperature $T_m$ remains nearly unchanged, whereas the characteristic field scale of the magnetization process varies strongly with thickness. Direct comparison between closely thickness-matched transport and magnetic measurements reveals that the surface Hall response is independent of the magnetization, supporting the unconventional origin of the surface Hall effect. First-principles calculations yield a finite bulk intrinsic Hall conductivity that is substantially smaller than the experimental response, further supporting a surface-derived mechanism. Although the microscopic origin of the surface Hall effect remains to be established, these results identify EuTi$_3$Bi$_4$ as a compelling platform for exploring large, thickness-dependent intrinsic Hall transport and effective surface electronic contributions in magnetic kagome materials.

\section*{Acknowledgements}
T.L. and R.Z. acknowledge support from the National Key R\&D Program of China (No. 2021YFA1401600). The work was also supported by the Ministry of Science and Technology of China under No. 2022YFA1402702 and by the National Natural Science Foundation of China under Grants No. 12334008 and No. 12374148.

\section*{Author contributions}
T.L. designed and supervised the experiments and coordinated collaborations among research groups. J.H.C. performed all transport and magnetization measurements. T.S. and B.Y. provided the EuTi$_3$Bi$_4$ samples and conducted X-ray Laue data collection, XRD, and EDX characterization. J.J.C., Q.D., and R.Z. provided support for Laue measurements. M.P. and H.H. provided all the theoretical calculation results. All authors discussed the results and provided feedback on the manuscript.

\section*{Competing interests}
The authors declare no competing interests.

\section*{Data Availability}
The data that support the findings of this study are available from the corresponding author upon reasonable request.

\appendix
\section{Appendix}

\textit{Sample growth.}
EuTi$_3$Bi$_4$ single crystals were grown using a molten Bi flux method.
High-purity Eu pieces (PrMat, 99.9\%), Ti granules (Thermo Fisher Scientific, 99.99\%), and Bi granules (Aladdin, 99.999\%) were mixed in a molar ratio of 2:3:12, loaded into an alumina crucible, and sealed in an evacuated quartz ampule.
The quartz ampule was heated to 1050~$^\circ$C at a rate of 200~$^\circ$C/h.
After being held at this temperature for more than 24~h, the ampule was slowly cooled to 500~$^\circ$C at a rate of 2~$^\circ$C/h.
The excess Bi flux was removed by centrifugation, yielding single crystals with typical dimensions of 2~mm $\times$ 2~mm $\times$ 0.3~mm and a platelet-like morphology.

The crystal structure of EuTi$_3$Bi$_4$ single crystals was examined by room-temperature X-ray diffraction (XRD) using an Empyrean X-ray diffractometer with Cu K$\alpha$ radiation (Panalytical).
EuTi$_3$Bi$_4$ crystallizes in a centrosymmetric orthorhombic structure with space group Fmmm (No.~69).
XRD measurements show a series of $(00l)$ reflections, consistent with the platelet morphology and indicating that the crystallographic $c$ axis is perpendicular to the crystal plane.
The crystal orientation and quality were further examined by Laue back-reflection measurements.
The atomic composition of the EuTi$_3$Bi$_4$ single crystals was measured by energy-dispersive X-ray spectroscopy (EDX).
The measured Eu:Ti:Bi atomic ratio is approximately 0.9:3:4.2, close to the nominal stoichiometric ratio of 1:3:4.

\textit{Transport measurements.}
Electrical transport measurements were performed using a standard six-terminal configuration in a Quantum Design Physical Property Measurement System.
Unless otherwise specified, the electrical current was applied within the crystal plane and the magnetic field was applied along the crystallographic $c$ axis.
For the systematic thickness-dependent measurements, samples with thicknesses
$t=6.5$, 12, 46, 280, and 580~$\mu$m were measured under the same field orientation.
The 580-$\mu$m sample was used as the bulk-dominated experimental reference in the thickness-scaling analysis.
A representative exfoliated thin flake with a thickness of approximately 10~$\mu$m and a bulk crystal with a thickness of approximately 370~$\mu$m were additionally measured for comparison, as shown in the Supplemental Material.
Electrical contacts were made by attaching gold wires with conductive silver paste.
The longitudinal and transverse resistivities were obtained from the measured sample geometry and thickness.

The Hall resistivity was obtained by antisymmetrizing the transverse resistivity with respect to magnetic field,
\begin{equation}
\rho_{yx}(H)
=
\frac{
\rho_{yx}^{\rm raw}(+H)
-
\rho_{yx}^{\rm raw}(-H)
}{2},
\end{equation}
whereas the longitudinal resistivity was obtained from the symmetrized component,
\begin{equation}
\rho_{xx}(H)
=
\frac{
\rho_{xx}^{\rm raw}(+H)
+
\rho_{xx}^{\rm raw}(-H)
}{2}.
\end{equation}
With the present definition of $\rho_{yx}$, the longitudinal and Hall conductivities were obtained by inversion of the resistivity tensor,
\begin{equation}
\sigma_{xx}
=
\frac{\rho_{xx}}
{\rho_{xx}^{2}+\rho_{yx}^{2}},
\end{equation}
and
\begin{equation}
\sigma_{xy}
=
\frac{\rho_{yx}}
{\rho_{xx}^{2}+\rho_{yx}^{2}}.
\end{equation}
The Hall angle was defined as
\begin{equation}
\tan\theta_H
=
\frac{\sigma_{xy}}{\sigma_{xx}}.
\end{equation}

\textit{Magnetic measurements.}
Magnetic susceptibility and isothermal magnetization were measured using a Quantum Design Magnetic Property Measurement System.
Measurements were performed for both $H\parallel c$ and $H\parallel a$ configurations for the bulk magnetic characterization.
For the thickness-dependent measurements with $H\parallel c$, samples with thicknesses
$t=8$, 22, 57, 110, and 210~$\mu$m were measured, together with a 370-$\mu$m bulk reference.
The magnetic transition temperature $T_m$ was determined from the temperature-dependent magnetization and its temperature derivative.
To characterize the field scale of the magnetization process, the characteristic fields $H_{25}$, $H_{50}$, and $H_{75}$ were defined as the fields required to reach 25\%, 50\%, and 75\%, respectively, of the experimental high-field magnetization.
Detailed definitions and analysis procedures are provided in the Supplemental Material.

\textit{First-principles calculations.}
First-principles calculations are performed within the framework of density-functional theory (DFT) using the projector augmented-wave method and the Perdew-Burke-Ernzerhof-type exchange-correlation functional\cite{PRL_GGA}, as implemented in the Vienna \textit{ab initio} simulation package (VASP)\cite{PRB_AB}.
The cutoff energy of the plane-wave basis is set to 500~eV.
For Brillouin-zone sampling, a $\Gamma$-centered $8\times8\times8$ k-mesh is used for the ferromagnetic (FM) configuration, while a $\Gamma$-centered $11\times11\times13$ k-mesh is adopted for the antiferromagnetic (AFM) configuration.
Spin-orbit coupling (SOC) is included self-consistently in the calculations.
All crystal structures are fully optimized until the residual forces are less than $0.01$~eV/\AA~and the change in total energy is less than 0.01~meV.
The correlation effect of the Eu $f$ electrons is treated by the DFT+$U$ method with $U=6$~eV.
We construct maximally localized Wannier functions (MLWFs) and derive a Wannier-based \textit{ab initio} tight-binding model for each structure using the Wannier90 code\cite{Wannier}.
Based on the Wannier representation, we calculate the anomalous Hall conductivity.
The surface electronic structure is further examined using slab calculations.

\clearpage
\onecolumngrid

\begin{figure}[p]
\centering
\includegraphics[width=\textwidth]{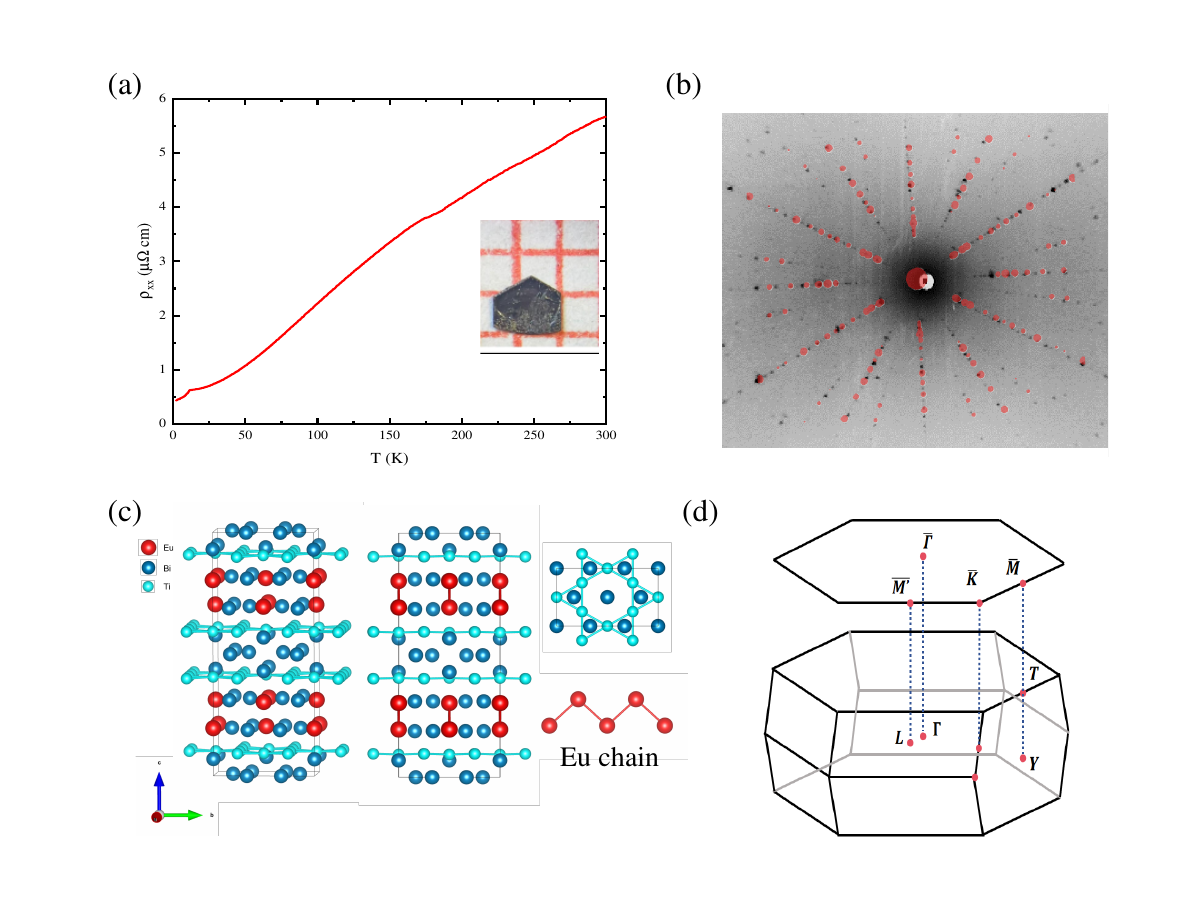}
\caption{
\textbf{Crystal structure and basic characterization of EuTi$_3$Bi$_4$.}
(a) Temperature dependence of the zero-field longitudinal
resistivity $\rho_{xx}(T)$ of EuTi$_3$Bi$_4$, showing
metallic behavior and a low-temperature anomaly near 11 K.
Inset: Optical image of a representative single crystal.
Each grid square corresponds to $1 \times 1$ mm$^2$.
(b) Laue back-reflection pattern of a EuTi$_3$Bi$_4$ single crystal,
together with the simulated pattern.
(c) Crystal structure of EuTi$_3$Bi$_4$, showing the Ti--Bi network
and Eu atomic chains.
(d) Three-dimensional Brillouin zone of the orthorhombic lattice
and the corresponding surface-projected high-symmetry points.
}
\label{fig1}
\end{figure}

\begin{figure}[p]
\centering
\includegraphics[width=\textwidth]{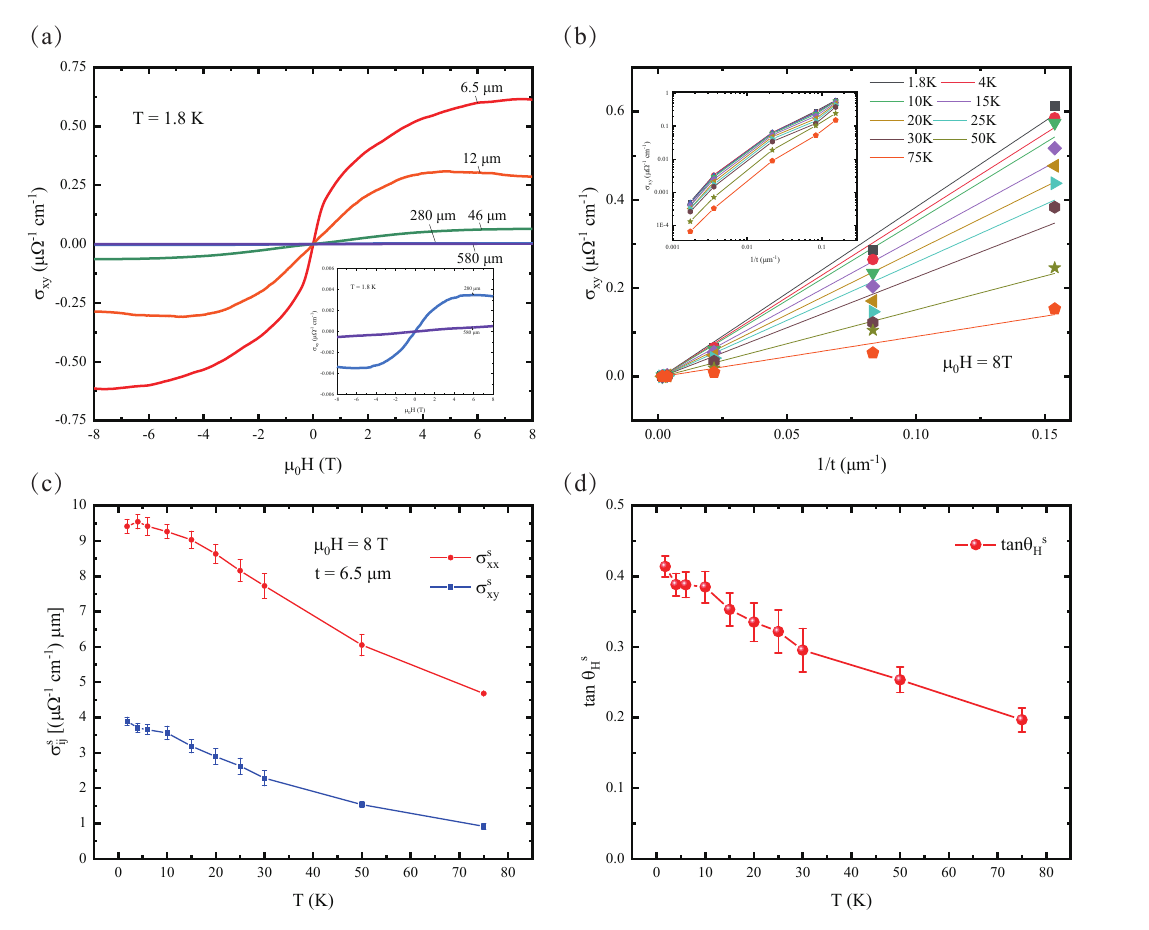}
\caption{
\textbf{Thickness-dependent Hall response and conductivity scaling
in EuTi$_3$Bi$_4$.}
(a) Magnetic-field dependence of the Hall conductivity $\sigma_{xy}$
at 1.8 K for samples with thicknesses
$t=6.5$, 12, 46, 280, and 580~$\mu$m.
Inset: Hall conductivity of the 280- and 580-$\mu$m samples
shown on an expanded vertical scale for clarity.
(b) Hall conductivity $\sigma_{xy}$ at $\mu_0H=8$ T plotted
as a function of inverse sample thickness $1/t$ at selected temperatures.
The solid lines are fits to
$\sigma_{xy}(t)-\sigma_{xy}(t_{\rm ref})
=\sigma_{xy}^{s}(1/t-1/t_{\rm ref})$,
where $t_{\rm ref}=580~\mu$m is taken as the bulk-dominated
experimental reference and $\sigma_{xy}^{s}$ represents the surface contribution.
The inset shows the same data on logarithmic axes.
(c) Temperature dependence of the extracted
$\sigma_{xx}^{s}$ and $\sigma_{xy}^{s}$ at $\mu_0H=8$ T.
(d) Corresponding surface Hall angle,
$\tan\theta_H^{s}=\sigma_{xy}^{s}/\sigma_{xx}^{s}$.
Error bars in (c) represent one standard error of the fitted slopes,
and those in (d) are obtained by standard error propagation.
}
\label{fig2}
\end{figure}

\begin{figure}[p]
\centering
\includegraphics[width=\textwidth]{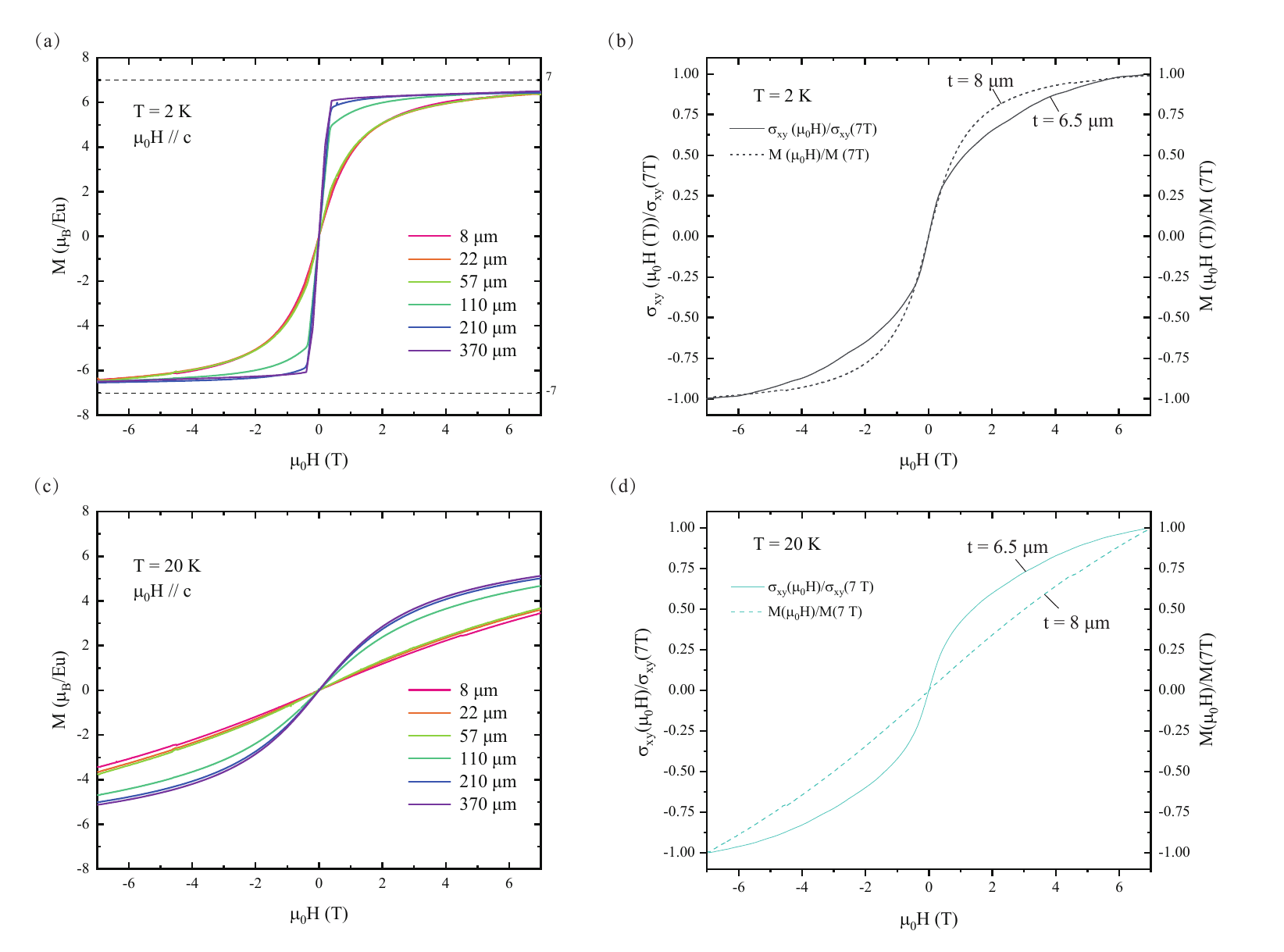}
\caption{
\textbf{Thickness-dependent magnetization and comparison with
the normalized Hall response in EuTi$_3$Bi$_4$.}
(a,c) Isothermal magnetization curves $M(H)$ at 2 and 20 K, respectively,
with $H\parallel c$ for samples with thicknesses
$t=8$, 22, 57, 110, 210, and 370~$\mu$m.
The horizontal dashed lines in (a) mark
$\pm7~\mu_B/{\rm Eu}$.
(b) Comparison between the normalized Hall conductivity
$\sigma_{xy}(H)/\sigma_{xy}(7~{\rm T})$
of the 6.5-$\mu$m transport sample at 1.8 K
and the normalized magnetization
$M(H)/M(7~{\rm T})$
of the 8-$\mu$m magnetization sample at 2 K.
These are distinct specimens with closely matched thicknesses,
each being the thinnest sample in its respective measurement series.
(d) Corresponding comparison at 20 K between the normalized
Hall conductivity of the 6.5-$\mu$m transport sample
and the normalized magnetization of the 8-$\mu$m magnetization sample.
Solid and dashed curves in (b,d) denote the normalized
Hall conductivity and magnetization, respectively.
}
\label{fig3}
\end{figure}

\begin{figure}[p]
\centering
\includegraphics[width=\textwidth]{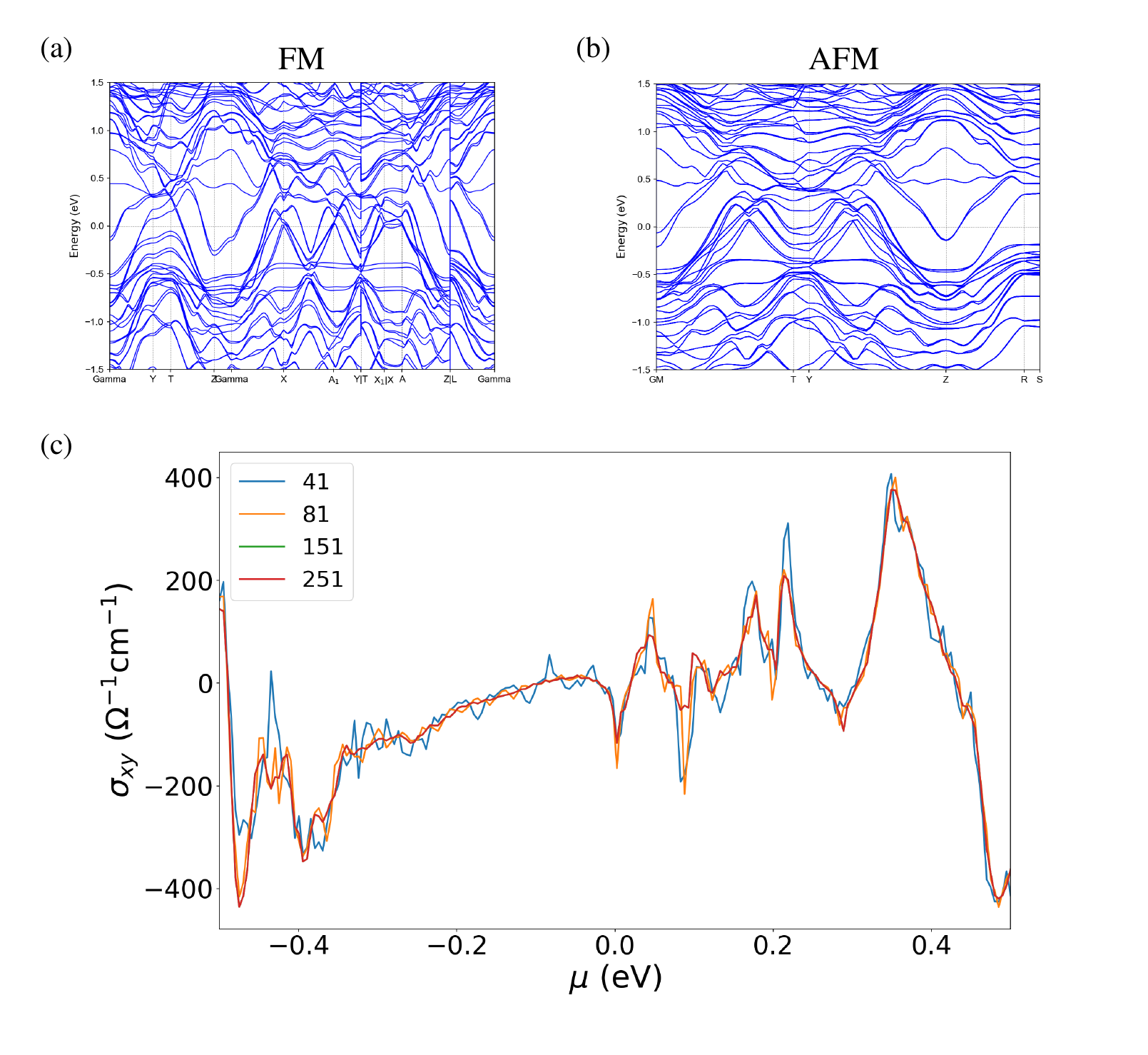}
\caption{
\textbf{Calculated bulk electronic structure and intrinsic Hall
conductivity of EuTi$_3$Bi$_4$.}
(a,b) Calculated electronic band structures of the ferromagnetic
reference configuration and the antiferromagnetic configuration,
respectively.
(c) Calculated intrinsic Hall conductivity $\sigma_{xy}$
as a function of chemical potential for the ferromagnetic
reference configuration.
}
\label{fig4}
\end{figure}

\clearpage
\twocolumngrid
\makeatletter
\let\@hangfrom@section\OriginalHangSection
\let\@sectioncntformat\OriginalSectionFormat
\let\cl@section\OriginalSectionResets
\let\thesection\OriginalSectionNumber
\let\thesubsection\OriginalSubsectionNumber
\def\theequation@prefix{}
\@booleantrue\preprintsty@sw
\input{aps12pt4-2.rtx}
\oddsidemargin=0pt
\evensidemargin=0pt
\def\baselinestretch{1.5}
\let\section\section@preprintsty
\let\subsection\subsection@preprintsty
\let\subsubsection\subsubsection@preprintsty
\ps@preprint
\topsep=10pt plus 4pt minus 6pt
\normalsize
\onecolumngrid
\makeatother
\setcounter{secnumdepth}{4}
\setcounter{page}{1}
\setcounter{section}{0}
\setcounter{subsection}{0}
\setcounter{equation}{0}
\setcounter{figure}{0}
\setcounter{table}{0}
\renewcommand{\theequation}{S\arabic{equation}}
\renewcommand{\thefigure}{S\arabic{figure}}
\renewcommand{\thetable}{S\arabic{table}}

\section{Structural and Compositional Characterization}\label{sec:structure}

\begin{figure}[!ht]
\centering
\includegraphics[width=1\linewidth]{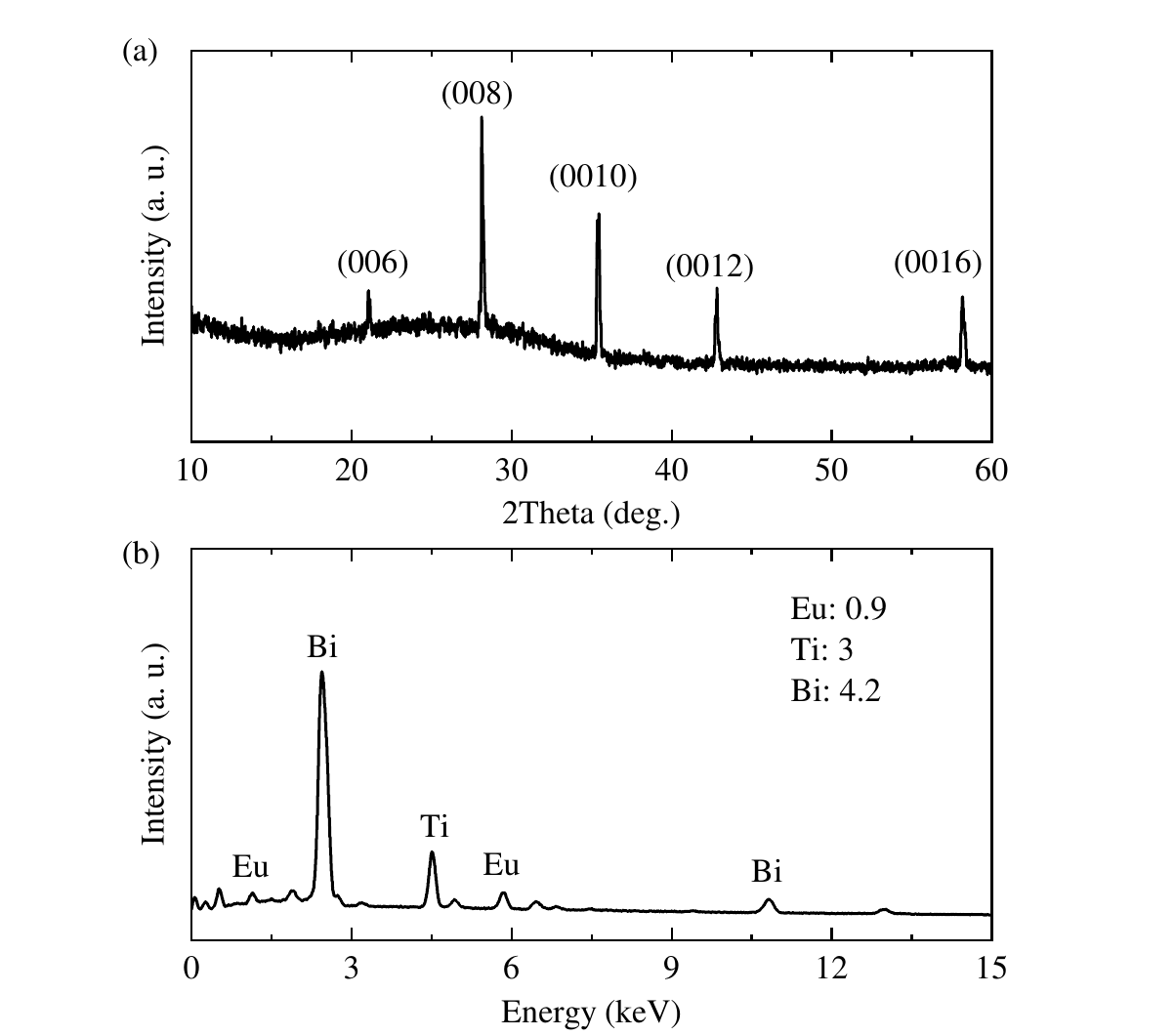}
\caption{
\textbf{X-ray diffraction and energy-dispersive X-ray spectroscopy of EuTi$_3$Bi$_4$ single crystals.}
(a) Room-temperature X-ray diffraction pattern measured on a EuTi$_3$Bi$_4$ single crystal. The observed $(00l)$ reflections, including the (006), (008), (0010), (0012), and (0016) peaks, are consistent with the platelet morphology and confirm that the crystallographic $c$ axis is perpendicular to the crystal plane. Together with the Laue diffraction pattern shown in the main text, these measurements confirm the high crystalline quality of the samples.
(b) Representative energy-dispersive X-ray spectroscopy spectrum showing the characteristic elemental peaks of Eu, Ti, and Bi. The measured Eu:Ti:Bi atomic ratio is approximately $0.9:3:4.2$, close to the nominal stoichiometric ratio of $1:3:4$.
}
\label{fig:supp_xrd_edx}\label{figS1}
\end{figure}

\clearpage
\section{Electrical Transport of Bulk and Thin-Flake Samples}\label{sec:transport}
\begin{figure}[!ht]
\centering
\includegraphics[width=1\linewidth]{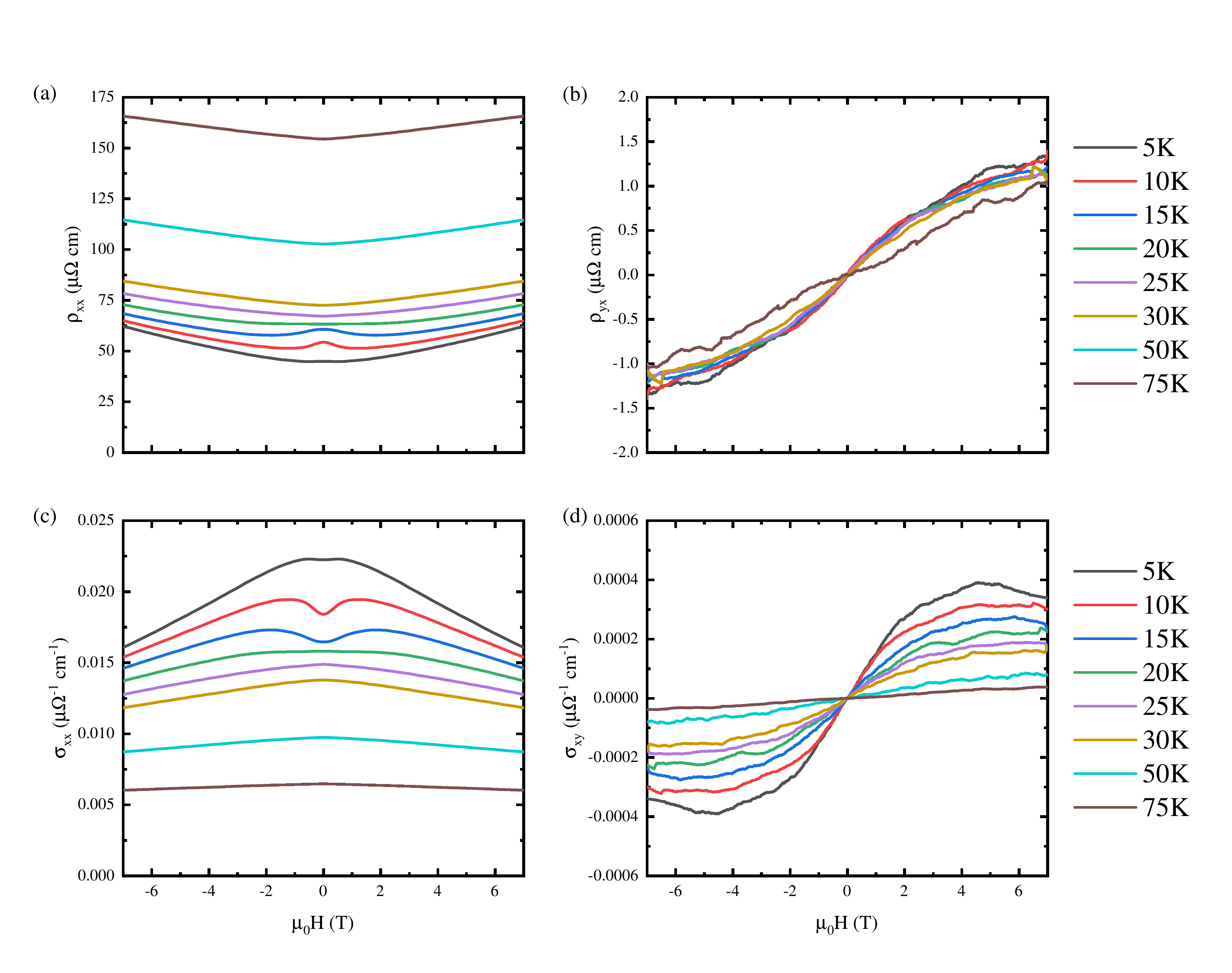}
\caption{
\textbf{Field-dependent electrical transport of a bulk EuTi$_3$Bi$_4$ crystal.}
(a) Longitudinal resistivity $\rho_{xx}$ as a function of magnetic field at selected temperatures.
(b) Corresponding Hall resistivity $\rho_{yx}$.
(c) Longitudinal conductivity $\sigma_{xx}$ obtained by tensor inversion of the measured resistivity components.
(d) Hall conductivity $\sigma_{xy}$ as a function of magnetic field.
The sample thickness is approximately $370~\mu$m, and the magnetic field is applied along the crystallographic $c$ axis.
}
\label{fig:supp_bulk_transport}\label{figS2}
\end{figure}

\begin{figure}[!ht]
\centering
\includegraphics[width=1\linewidth]{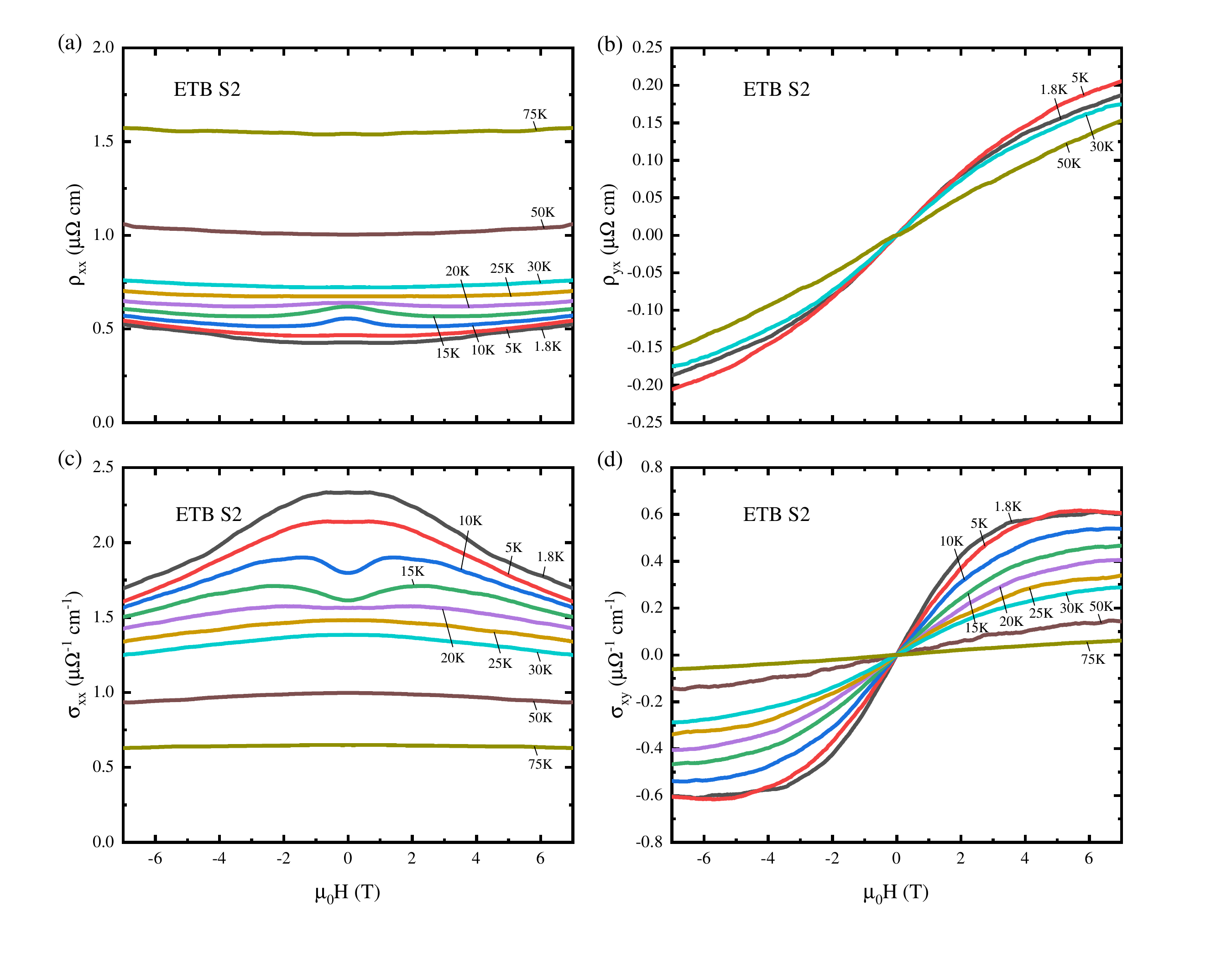}
\caption{
\textbf{Field-dependent electrical transport of a representative exfoliated EuTi$_3$Bi$_4$ thin flake.}
(a) Magnetic-field dependence of the longitudinal resistivity $\rho_{xx}$ measured at selected temperatures.
(b) Hall resistivity $\rho_{yx}$ as a function of magnetic field.
(c) Longitudinal conductivity $\sigma_{xx}$ obtained by tensor inversion of the measured resistivity components.
(d) Hall conductivity $\sigma_{xy}$ as a function of magnetic field.
The representative thin flake has a thickness of approximately $10~\mu$m, and the magnetic field is applied along the crystallographic $c$ axis.
}
\label{fig:supp_thin_transport}\label{figS3}
\end{figure}

\begin{figure}[!ht]
\centering
\includegraphics[width=0.88\linewidth]{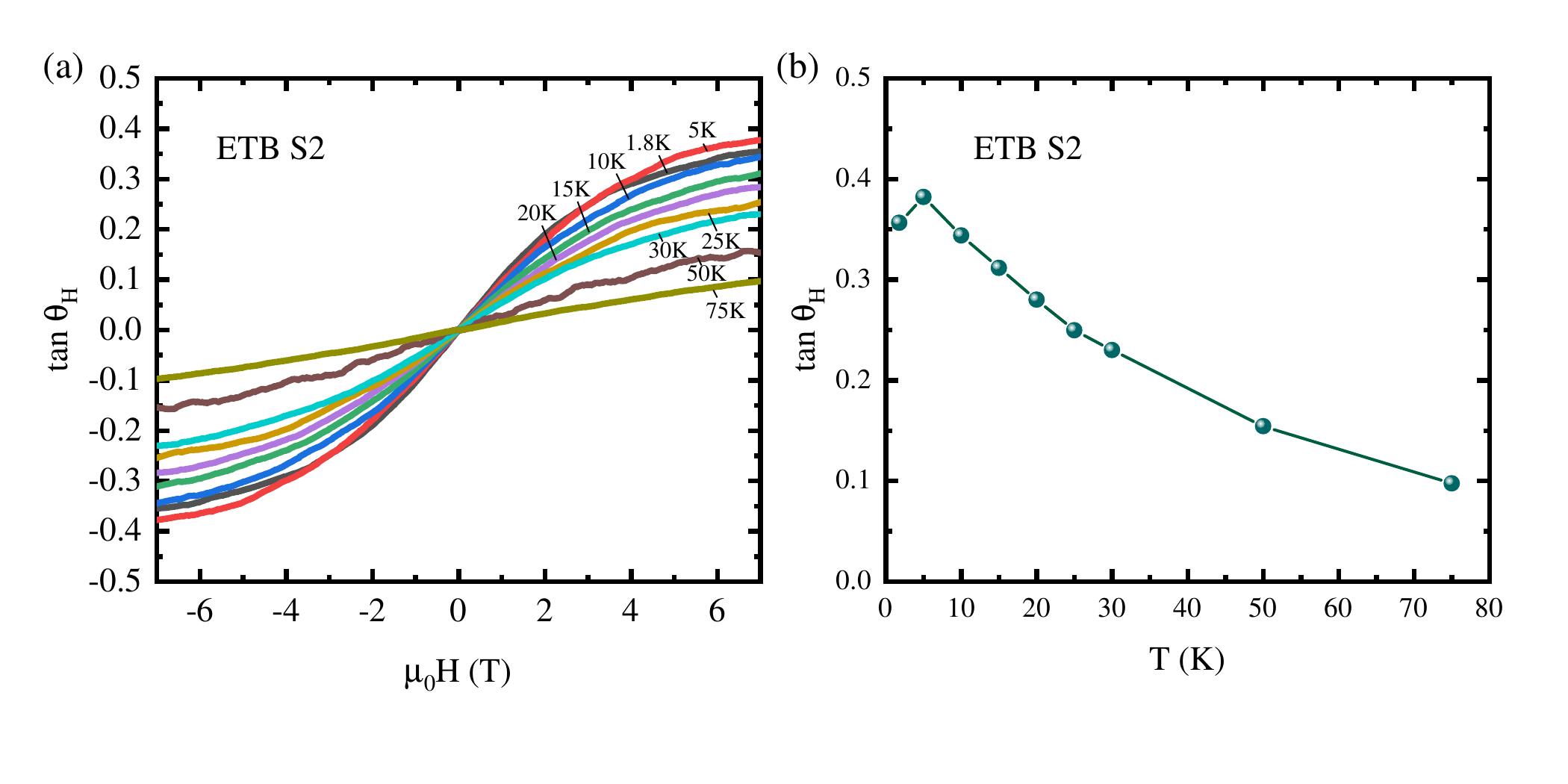}
\caption{
\textbf{Hall angle of the representative exfoliated EuTi$_3$Bi$_4$ thin flake shown in Fig.~\ref{fig:supp_thin_transport}.}
(a) Magnetic-field dependence of the Hall angle,
$\tan\theta_H=\sigma_{xy}/\sigma_{xx}$,
at selected temperatures.
(b) Temperature dependence of the maximum absolute value of $\tan\theta_H$ extracted from the field-dependent curves.
The maximum Hall angle reaches approximately 0.38 near 5 K and decreases with increasing temperature.
}
\label{fig:supp_hall_angle}\label{figS4}
\end{figure}

Figures~\ref{fig:supp_bulk_transport} and \ref{fig:supp_thin_transport} compare representative bulk and exfoliated thin-flake specimens. Figure~\ref{fig:supp_hall_angle} shows the Hall angle of the thin flake in Fig.~\ref{fig:supp_thin_transport}. This representative approximately 10-$\mu$m flake is distinct from the 6.5-$\mu$m specimen in the systematic thickness series.


\clearpage
\section{Thickness-Dependent Electrical Transport}\label{sec:thickness_transport}

\begin{figure}[!ht]
\centering
\includegraphics[width=1\linewidth]{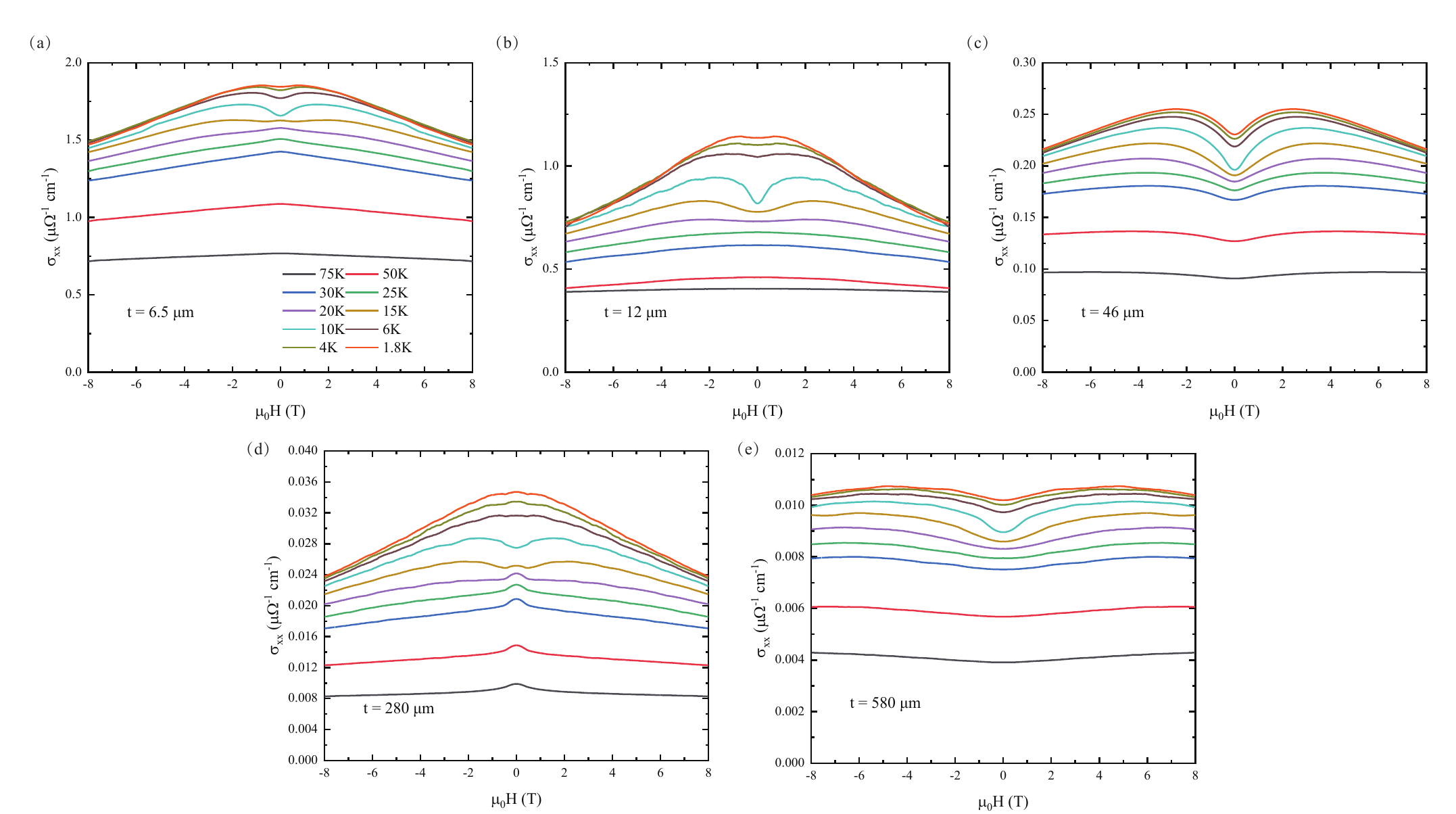}
\caption{
\textbf{Magnetic-field dependence of the longitudinal conductivity for EuTi$_3$Bi$_4$ samples with different thicknesses.}
Longitudinal conductivity $\sigma_{xx}(H)$ measured at selected temperatures for samples with thicknesses
(a) $t=6.5~\mu$m,
(b) $t=12~\mu$m,
(c) $t=46~\mu$m,
(d) $t=280~\mu$m, and
(e) $t=580~\mu$m.
All measurements were performed with the magnetic field applied along the crystallographic $c$ axis. The data span temperatures from 1.8 to 75 K and provide the full field-dependent data used for the thickness-scaling analysis presented in the main text.
}
\label{fig:supp_sigmaxx_thickness}\label{figS5}
\end{figure}
\begin{figure}[!ht]
\centering
\includegraphics[width=1\linewidth]{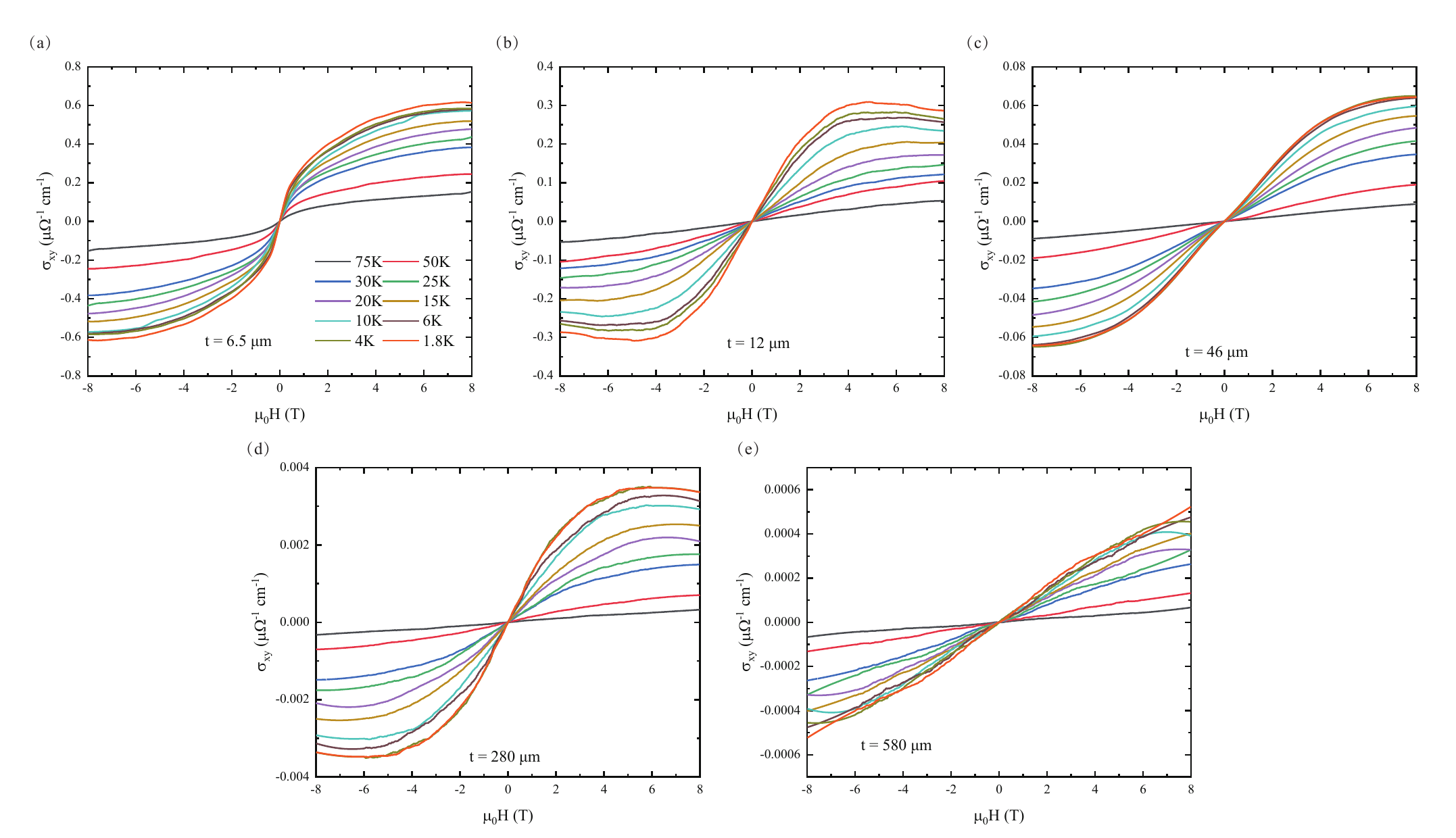}
\caption{
\textbf{Magnetic-field dependence of the Hall conductivity for EuTi$_3$Bi$_4$ samples with different thicknesses.}
Hall conductivity $\sigma_{xy}(H)$ measured at selected temperatures for samples with thicknesses
(a) $t=6.5~\mu$m,
(b) $t=12~\mu$m,
(c) $t=46~\mu$m,
(d) $t=280~\mu$m, and
(e) $t=580~\mu$m.
All measurements were performed with the magnetic field applied along the crystallographic $c$ axis. The magnitude of $\sigma_{xy}$ systematically increases with decreasing sample thickness over the investigated temperature range.
}
\label{fig:supp_sigmaxy_thickness}\label{figS6}
\end{figure}
\begin{figure}[!ht]
\centering
\includegraphics[width=1\linewidth]{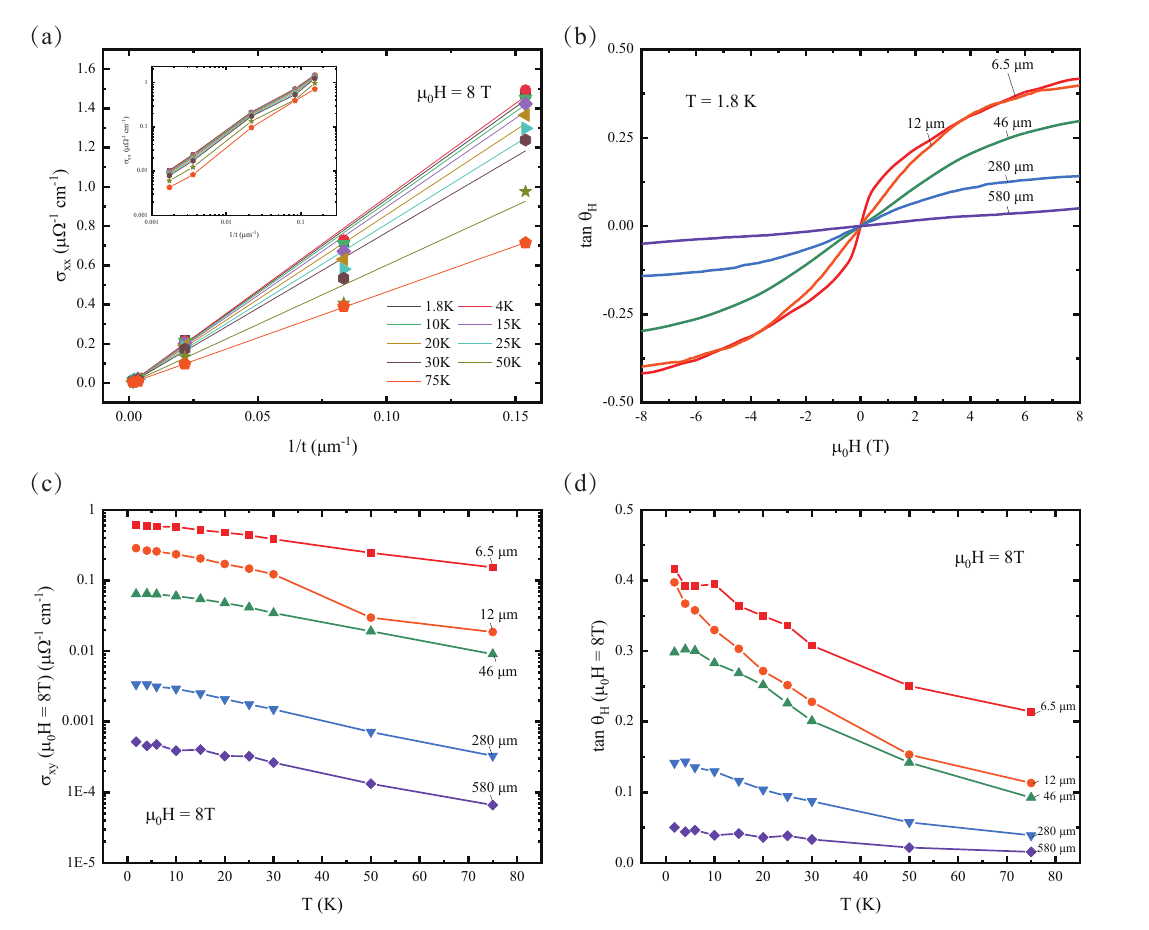}
\caption{
\textbf{Longitudinal-conductivity scaling and thickness-dependent Hall response of EuTi$_3$Bi$_4$.}
(a) Longitudinal conductivity $\sigma_{xx}$ at $\mu_0H=8$ T plotted as a function of inverse sample thickness $1/t$ at selected temperatures. Solid lines are fits to Eq.~(\ref{eq:thickness_scaling}) with $ij=xx$ and $t_{\mathrm{ref}}=580~\mu$m. The inset shows the same data on logarithmic axes.
(b) Magnetic-field dependence of the Hall angle $\tan\theta_H=\sigma_{xy}/\sigma_{xx}$ at 1.8 K.
(c) Temperature dependence of the Hall conductivity $\sigma_{xy}$ at $\mu_0H=8$ T; the vertical axis is logarithmic.
(d) Temperature dependence of $\tan\theta_H$ at $\mu_0H=8$ T.
The thickness series in all panels comprises $t=6.5$, 12, 46, 280, and 580~$\mu$m.
}
\label{fig:supp_scaling_hall_summary}\label{figS7}
\end{figure}
\begin{figure}[!ht]
\centering
\includegraphics[width=1\linewidth]{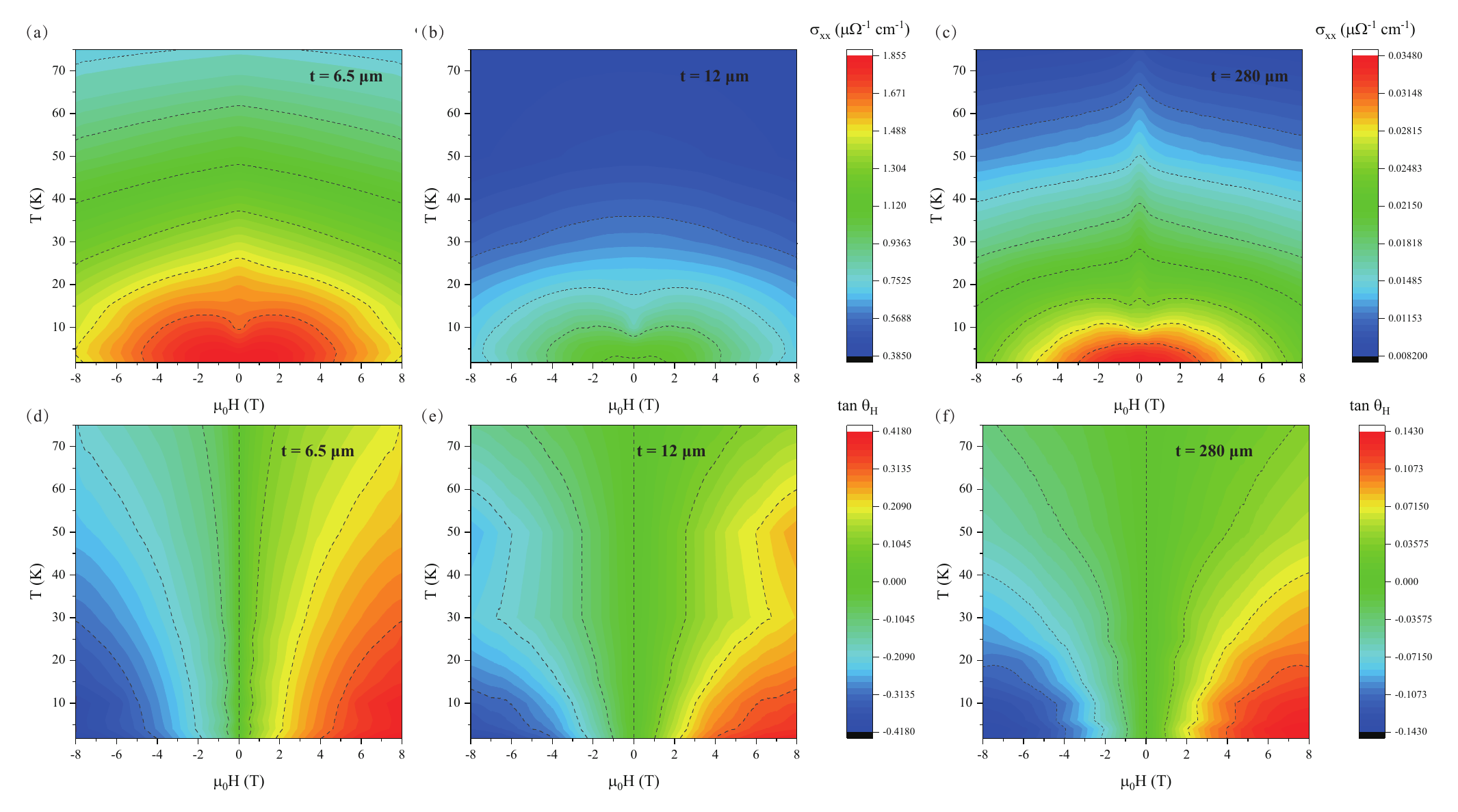}
\caption{
\textbf{Magnetic-field and temperature evolution of the transport response in EuTi$_3$Bi$_4$ samples with representative thicknesses.}
(a--c) Contour maps of the longitudinal conductivity
$\sigma_{xx}(H,T)$ for samples with thicknesses
$t=6.5$, 12, and 280~$\mu$m, respectively.
(d--f) Corresponding contour maps of the Hall angle
$\tan\theta_H(H,T)=\sigma_{xy}/\sigma_{xx}$.
The maps summarize the evolution of the longitudinal and transverse transport responses with magnetic field, temperature, and sample thickness. Panels (a,b) share the same $\sigma_{xx}$ color scale, whereas panel (c) uses an independent scale because of the substantially smaller conductivity of the thicker sample. Likewise, panels (d,e) share a common Hall-angle scale, while panel (f) is displayed using an independent scale.
}
\label{fig:supp_heatmap}\label{figS8}
\end{figure}

\clearpage
\newpage
\subsection{Thickness-scaling model}
\label{sec:thickness_model}

To quantify the systematic thickness dependence of the
longitudinal and Hall conductivities, we use a phenomenological
parallel-channel model consisting of a thickness-independent
bulk conductivity and a surface contribution to the sheet conductivity. The
analysis assumes that the bulk conductivity is approximately
independent of sample thickness over the investigated range.

For a sample with thickness $t$, the total sheet conductivity
can be written as

\begin{equation}
\mathcal{G}_{ij}(t)
=
\sigma_{ij}^{\mathrm{bulk}}\,t
+
\sigma_{ij}^{s},
\label{eq:sheet_conductance}
\end{equation}

where $i,j=x,y$, $\sigma_{ij}^{\mathrm{bulk}}$ denotes the
bulk conductivity, and $\sigma_{ij}^{s}$ denotes a
surface conductivity.

Dividing Eq.~(\ref{eq:sheet_conductance}) by the sample
thickness gives the experimentally reported three-dimensional
conductivity,

\begin{equation}
\sigma_{ij}(t)
=
\sigma_{ij}^{\mathrm{bulk}}
+
\frac{\sigma_{ij}^{s}}{t}.
\label{eq:sigma_total}
\end{equation}

For a reference sample with thickness $t_{\mathrm{ref}}$,

\begin{equation}
\sigma_{ij}(t_{\mathrm{ref}})
=
\sigma_{ij}^{\mathrm{bulk}}
+
\frac{\sigma_{ij}^{s}}{t_{\mathrm{ref}}}.
\label{eq:sigma_ref}
\end{equation}

Subtracting Eq.~(\ref{eq:sigma_ref}) from
Eq.~(\ref{eq:sigma_total}) eliminates the common bulk term and
yields

\begin{equation}
\sigma_{ij}(t)
-
\sigma_{ij}(t_{\mathrm{ref}})
=
\sigma_{ij}^{s}
\left(
\frac{1}{t}
-
\frac{1}{t_{\mathrm{ref}}}
\right).
\label{eq:thickness_scaling}
\end{equation}

In the analysis presented in the main text,
$t_{\mathrm{ref}}=580~\mu$m is used as a bulk-dominated
experimental reference rather than an ideal pure-bulk limit.
Accordingly, $\sigma_{ij}^{s}$ is obtained from the slope of
$\sigma_{ij}(t)-\sigma_{ij}(t_{\mathrm{ref}})$ plotted against
$1/t-1/t_{\mathrm{ref}}$.

The corresponding surface Hall angle is defined as

\begin{equation}
\tan\theta_H^{s}
=
\frac{\sigma_{xy}^{s}}{\sigma_{xx}^{s}}.
\label{eq:sheet_hall_angle}
\end{equation}

\clearpage

\section{Magnetic Properties}\label{sec:magnetism}
\begin{figure}[!ht]
\centering
\includegraphics[width=1\linewidth]{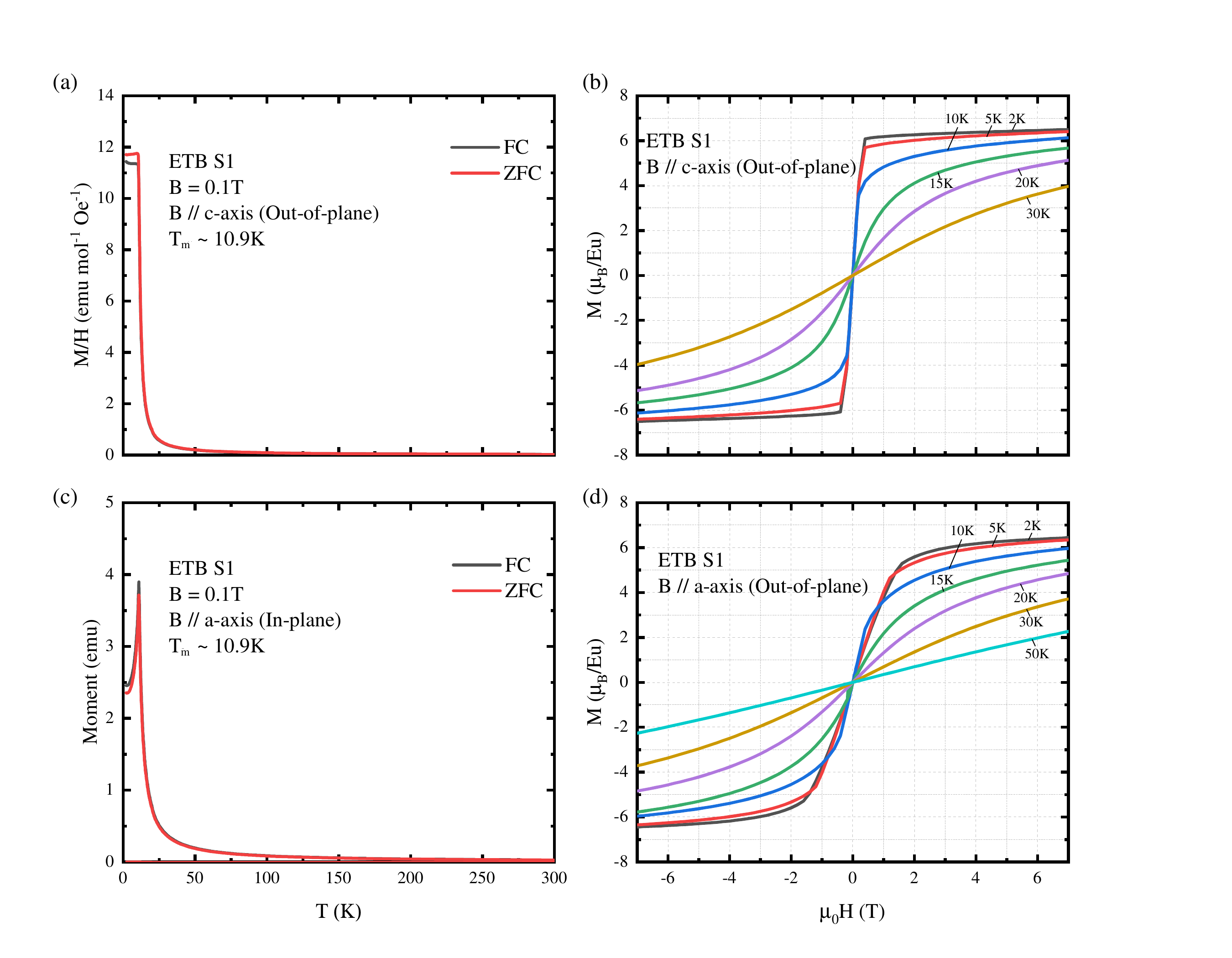}
\caption{
\textbf{Anisotropic magnetic response of a bulk EuTi$_3$Bi$_4$ crystal.}
(a,c) Temperature-dependent magnetic response measured under zero-field-cooled (ZFC) and field-cooled (FC) protocols for magnetic fields applied along the crystallographic $c$ axis and $a$ axis, respectively.
An anomaly appears near $T_m\sim10.9$ K for both field orientations.
(b,d) Isothermal magnetization $M(H)$ measured at selected temperatures for $H\parallel c$ and $H\parallel a$, respectively.
For $H\parallel c$, $M(H)$ increases rapidly at low fields and approaches a nearly saturated value, whereas the field evolution is more gradual for $H\parallel a$.
}
\label{fig:supp_bulk_magnetism}\label{figS9}
\end{figure}

\begin{figure}[!ht]
\centering
\includegraphics[width=1\linewidth]{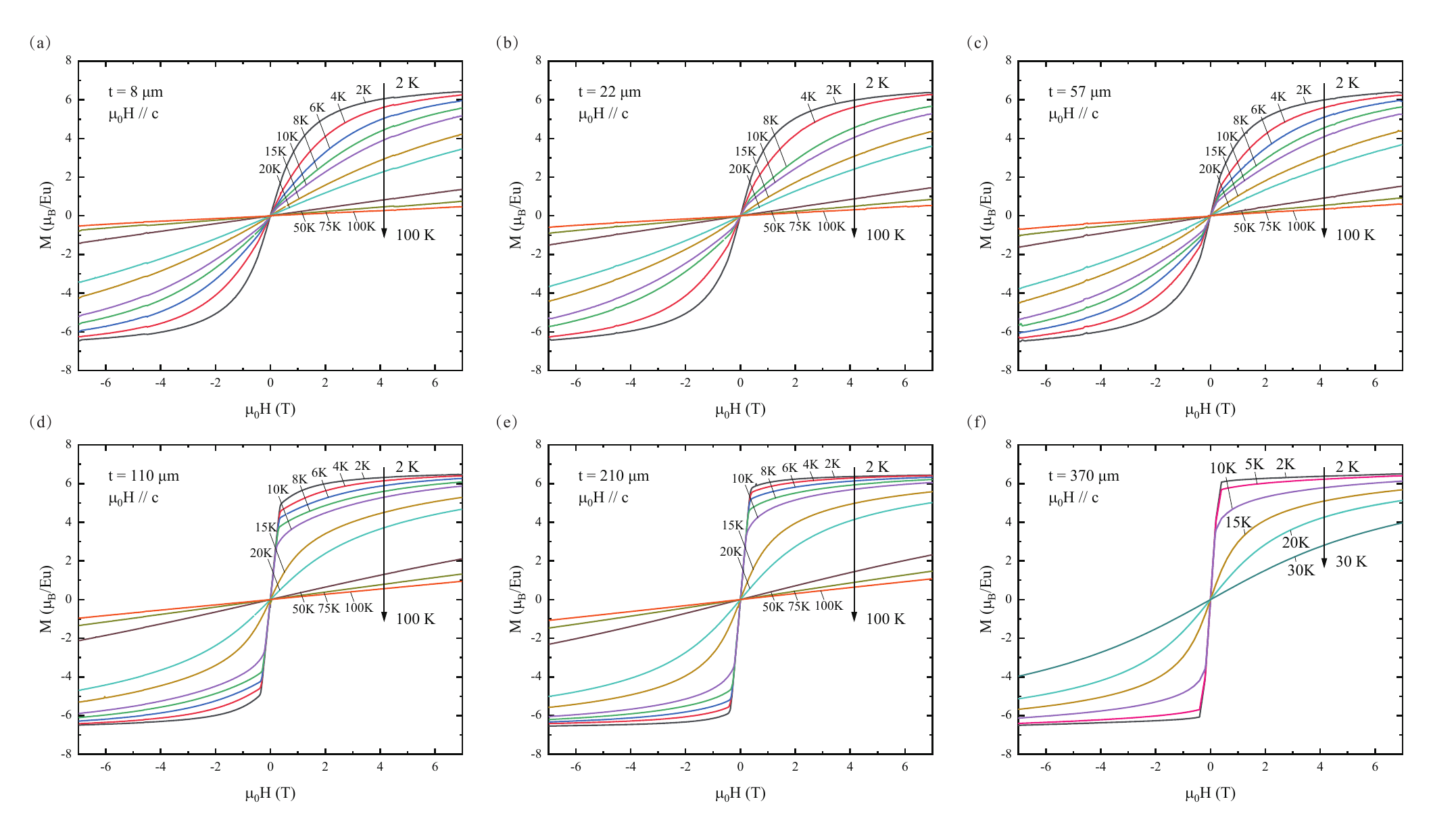}
\caption{
\textbf{Temperature-dependent isothermal magnetization of EuTi$_3$Bi$_4$ samples with different thicknesses.}
Magnetic-field dependence of the magnetization $M(H)$ for $H\parallel c$ at selected temperatures for samples with thicknesses
(a) $t=8~\mu$m,
(b) $t=22~\mu$m,
(c) $t=57~\mu$m,
(d) $t=110~\mu$m,
(e) $t=210~\mu$m, and
(f) $t=370~\mu$m.
The 8--210-$\mu$m samples were measured over an extended temperature range up to 100 K, whereas the 370-$\mu$m bulk reference was measured over a more limited temperature range.
The field scale of the magnetization process exhibits a pronounced thickness dependence.
}
\label{fig:supp_mh_thickness}\label{figS10}
\end{figure}

\begin{figure}[!ht]
\centering
\includegraphics[width=1\linewidth]{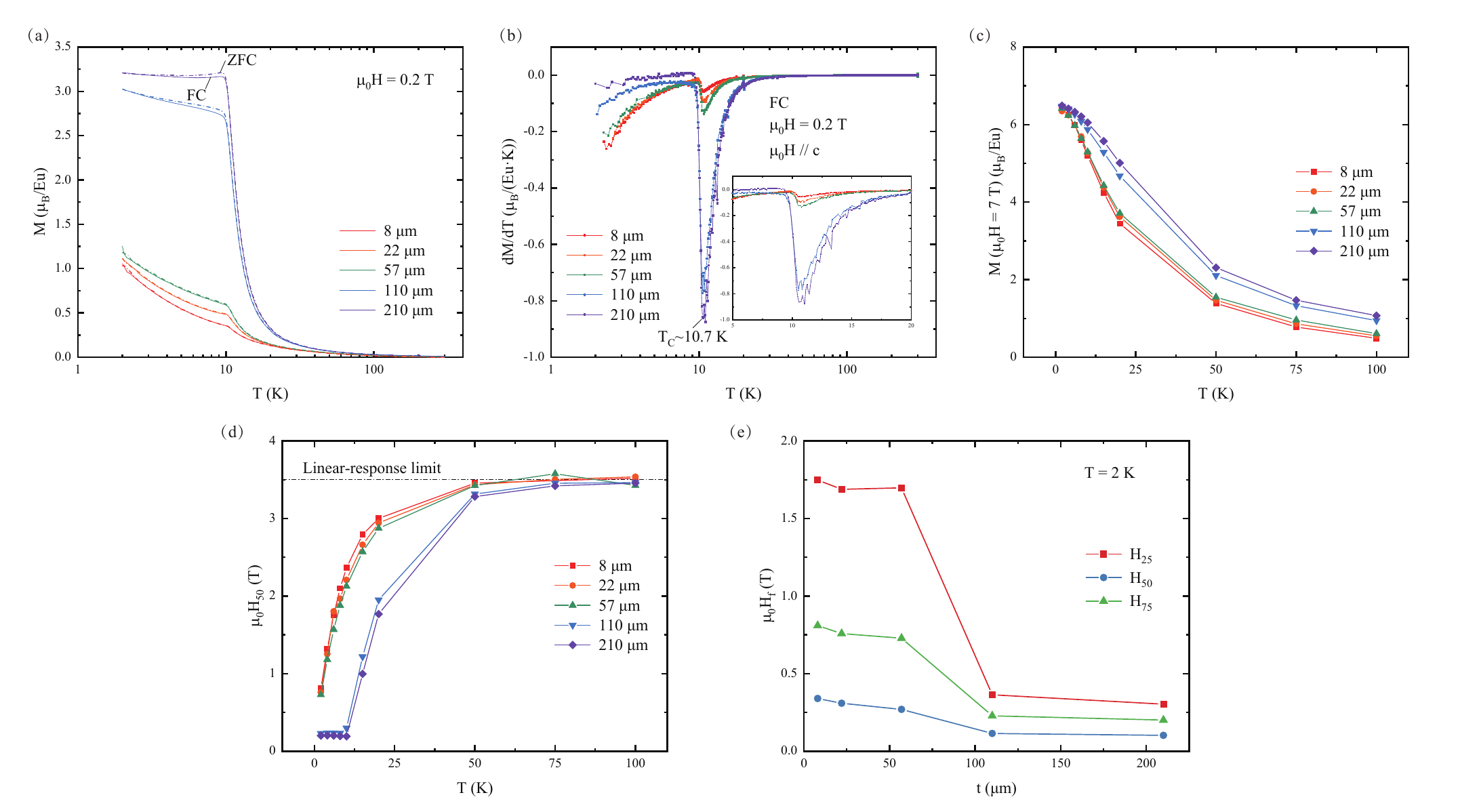}
\caption{
\textbf{Temperature-dependent magnetization and characteristic magnetic fields of EuTi$_3$Bi$_4$ samples with different thicknesses.}
(a) Temperature-dependent magnetization under field-cooled (FC) and zero-field-cooled (ZFC) conditions at $\mu_0H=0.2$ T with $H\parallel c$.
(b) Temperature derivative $dM/dT$ of the FC curves in (a). The inset enlarges the magnetic-transition region. The transition remains near $T_m\sim10.7$ K over the investigated thickness range.
(c) Temperature dependence of the high-field magnetization $M(\mu_0H=7~\mathrm{T})$.
(d) Temperature dependence of $H_{50}$, defined by Eqs.~(\ref{eq:mhigh})--(\ref{eq:hf_average}). The horizontal dashed line at 3.5 T indicates the linear-response limit $H_{\mathrm{max}}/2$ for $H_{\mathrm{max}}=7$ T.
(e) Thickness dependence of $H_{25}$, $H_{50}$, and $H_{75}$ at 2 K, defined by 25\%, 50\%, and 75\% of the experimental high-field magnetization, respectively.
The samples have thicknesses $t=8$, 22, 57, 110, and 210~$\mu$m, and the magnetic field is applied along the crystallographic $c$ axis.
}
\label{fig:supp_magnetic_scales}\label{figS11}
\end{figure}

Figure~\ref{fig:supp_bulk_magnetism} shows the magnetic anisotropy of a bulk crystal, and Fig.~\ref{fig:supp_mh_thickness} presents the full isothermal magnetization series. The magnetic transition and the characteristic fields extracted from these measurements are summarized in Fig.~\ref{fig:supp_magnetic_scales}.

\newpage
\subsection{Definition of the characteristic magnetic fields}\label{sec:magnetic_scales}

For the quantitative analysis in the main text, we first
define the experimental high-field magnetization at each
temperature as

\begin{equation}
M_{\mathrm{high}}
=
\frac{|M(H_{\min})|+|M(H_{\max})|}{2},
\label{eq:mhigh}
\end{equation}

where $H_{\min}$ and $H_{\max}$ are the negative- and
positive-field endpoints of the measurement, with
$|H|\simeq7$ T. For a fraction $f=0.25$, 0.50, or 0.75, the
fields $H_f^{+}$ and $H_f^{-}$ are obtained by interpolation
on the positive- and negative-field branches from

\begin{equation}
|M(H_f^{\pm})|=fM_{\mathrm{high}}.
\label{eq:hf_branch}
\end{equation}

The characteristic field is then defined as the average of
the two field magnitudes,

\begin{equation}
H_f
=
\frac{|H_f^{+}|+|H_f^{-}|}{2}.
\label{eq:hf_average}
\end{equation}

Accordingly, $H_{25}$, $H_{50}$, and $H_{75}$ quantify the
field required to reach 25\%, 50\%, and 75\% of the
experimental high-field magnetization, respectively. These
quantities characterize the field scale of the magnetization
process and should not be interpreted as conventional
saturation fields.

\clearpage
\section{Curie--Weiss Analysis}
\label{sec:curie_weiss}

To examine the high-temperature magnetic response of samples
with different thicknesses, the FC magnetization measured at
$\mu_0H=0.2$ T is converted to the molar magnetic
susceptibility and analyzed using the modified Curie--Weiss
expression

\begin{equation}
\chi(T)
=
\chi_0
+
\frac{C}{T-\theta_{\mathrm{CW}}},
\label{eq:curie_weiss}
\end{equation}

where $\chi_0$ is a temperature-independent susceptibility,
$C$ is the Curie constant, and $\theta_{\mathrm{CW}}$ is the
Curie--Weiss temperature. In the following, $\chi$ denotes
the molar susceptibility.

For magnetization expressed in units of $\mu_B/\mathrm{Eu}$,
the molar susceptibility in the cgs convention is obtained
from

\begin{equation}
\chi_{\mathrm{mol}}
=
\frac{N_A\mu_B}{H}
M
=
\frac{5585}{H(\mathrm{Oe})}
M(\mu_B/\mathrm{Eu}),
\label{eq:chi_conversion}
\end{equation}

where $N_A\mu_B\simeq5585$ emu mol$^{-1}$. For the present
measurements, $\mu_0H=0.2$ T corresponds to $H=2000$ Oe in
vacuum, giving

\begin{equation}
\chi_{\mathrm{mol}}
=
2.7925\,M(\mu_B/\mathrm{Eu}).
\label{eq:chi_conversion_02T}
\end{equation}

The effective magnetic moment is related to the Curie constant
by

\begin{equation}
\mu_{\mathrm{eff}}
=
2.828\sqrt{C},
\label{eq:mueff}
\end{equation}

where $\mu_{\mathrm{eff}}$ is expressed in $\mu_B/\mathrm{Eu}$
when $C$ is given in emu K mol$^{-1}$ Oe$^{-1}$. Because
EuTi$_3$Bi$_4$ contains one Eu ion per formula unit, the
result is quoted per Eu ion.

\begin{figure}[!ht]
\centering
\includegraphics[width=0.72\linewidth]{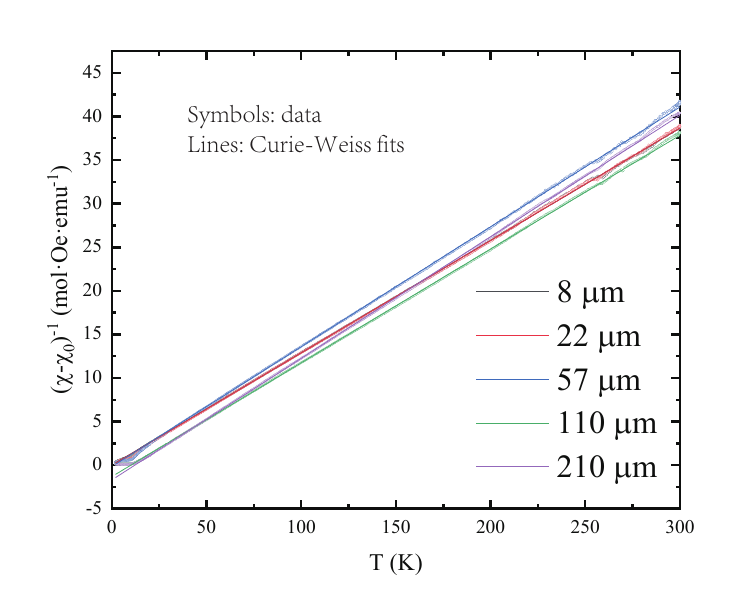}
\caption{
\textbf{Curie--Weiss analysis of EuTi$_3$Bi$_4$ samples with different thicknesses.}
Inverse molar susceptibility after subtraction of the fitted
temperature-independent contribution, $(\chi-\chi_0)^{-1}$,
plotted as a function of temperature for samples with
thicknesses $t=8$, 22, 57, 110, and 210~$\mu$m. Symbols
represent the experimental data, and solid lines represent
the linearized functions obtained from the modified
Curie--Weiss parameters. The parameters were determined by
direct fits of $\chi=\chi_0+C/(T-\theta_{\mathrm{CW}})$ over
50--300 K. The portions of the solid lines below 50 K are
extrapolations shown only for visualization and were not
included in the fitting procedure.
}
\label{fig:supp_curie_weiss}\label{figS12}
\end{figure}

The parameters $\chi_0$, $C$, and $\theta_{\mathrm{CW}}$ were
obtained by directly fitting Eq.~(\ref{eq:curie_weiss}) to the
susceptibility over the temperature range 50--300 K. The
fitted value of $\chi_0$ was then used to construct the
linearized representation shown in Fig.~\ref{fig:supp_curie_weiss}.
For visualization, Eq.~(\ref{eq:curie_weiss}) can be rewritten
as

\begin{equation}
\frac{1}{\chi-\chi_0}
=
\frac{1}{C}T
-
\frac{\theta_{\mathrm{CW}}}{C}.
\label{eq:curie_weiss_linear}
\end{equation}

Thus, if the linearized form is written as $y=aT+b$, its slope
and intercept satisfy

\begin{equation}
C=\frac{1}{a},
\qquad
\theta_{\mathrm{CW}}=-\frac{b}{a}.
\label{eq:cw_parameters}
\end{equation}

Although this linearized form is useful for displaying the
quality of the Curie--Weiss behavior, the fit parameters
reported below were obtained from the direct nonlinear fit to
Eq.~(\ref{eq:curie_weiss}).

\begin{table}[!ht]
\centering
\caption{
\textbf{Parameters obtained from the modified Curie--Weiss fits of EuTi$_3$Bi$_4$ samples with different thicknesses.}
The fitting range is 50--300 K.
}
\label{tab:curie_weiss}

\begin{ruledtabular}
\begin{tabular}{ccccc}

$t$ ($\mu$m)
&
$\chi_0$
&
$C$
&
$\theta_{\mathrm{CW}}$ (K)
&
$\mu_{\mathrm{eff}}$ ($\mu_B$/Eu)
\\

\hline

8
&
$-0.02986$
&
7.760
&
$-0.01$
&
7.878
\\

22
&
$-0.02444$
&
7.752
&
0.25
&
7.874
\\

57
&
$-0.00992$
&
7.272
&
1.23
&
7.626
\\

110
&
$-0.00077$
&
7.660
&
10.14
&
7.827
\\

210
&
$0.00236$
&
7.170
&
12.23
&
7.572
\\

\end{tabular}
\end{ruledtabular}

\vspace{3pt}

\begin{flushleft}
\footnotesize
$\chi_0$ is given in
emu mol$^{-1}$ Oe$^{-1}$, and
$C$ is given in
emu K mol$^{-1}$ Oe$^{-1}$.
\end{flushleft}

\end{table}

The extracted effective moments lie between approximately
$7.6$ and $7.9~\mu_B$/Eu, broadly consistent with the
free-ion value of $7.94~\mu_B$ expected for Eu$^{2+}$. The
fitted $\theta_{\mathrm{CW}}$ shows a thickness-dependent
variation. Because the extracted $\theta_{\mathrm{CW}}$ can be
sensitive to the fitted temperature-independent term $\chi_0$
and to the fitting range, we do not assign this variation to a
specific microscopic change in exchange coupling on the basis
of the Curie--Weiss fits alone.

\section{Comparison of the Normalized Hall Response and Magnetization}\label{sec:hall_m_comparison}
\begin{figure}[!ht]
\centering
\includegraphics[page=1,width=1\linewidth]{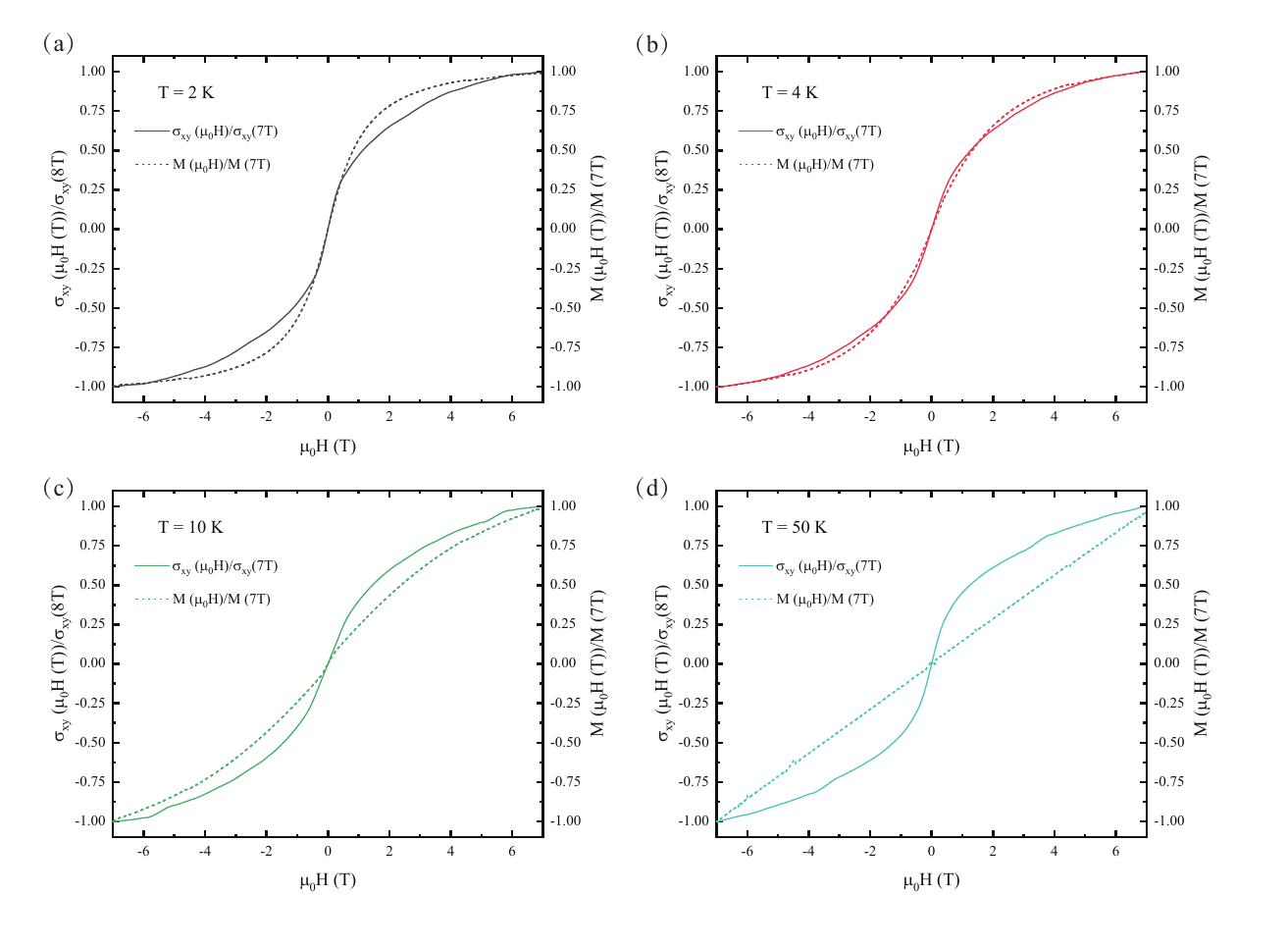}
\caption{
\textbf{Comparison between the normalized Hall response and magnetization in thin EuTi$_3$Bi$_4$ samples.}
The normalized Hall conductivity $\sigma_{xy}(H)/\sigma_{xy}(7~\mathrm{T})$ of the 6.5-$\mu$m transport sample is compared with the normalized magnetization $M(H)/M(7~\mathrm{T})$ of the 8-$\mu$m magnetic sample. These are distinct specimens with similar thicknesses and are the thinnest samples in their respective measurement series.
(a) Transport data at 1.8 K compared with magnetization data at 2 K.
(b--d) Corresponding comparisons at 4, 10, and 50 K, respectively.
Solid and dashed curves denote the normalized Hall conductivity and magnetization, respectively.
}
\label{fig:supp_normalized_hall_m}\label{figS13}
\end{figure}

Figure~\ref{fig:supp_normalized_hall_m} extends the comparison between the normalized Hall conductivity and magnetization to selected temperatures. The 6.5-$\mu$m transport specimen and 8-$\mu$m magnetic specimen are separate samples with similar thicknesses. Each response is normalized by its value at 7 T. The low-temperature comparison uses transport data at 1.8 K and magnetization data at 2 K.

\clearpage
\section{Calculated Slab Electronic Structure and Surface Spectral Function}\label{sec:surface_states}
\begin{figure}[!ht]
\centering
\includegraphics[width=1\linewidth]{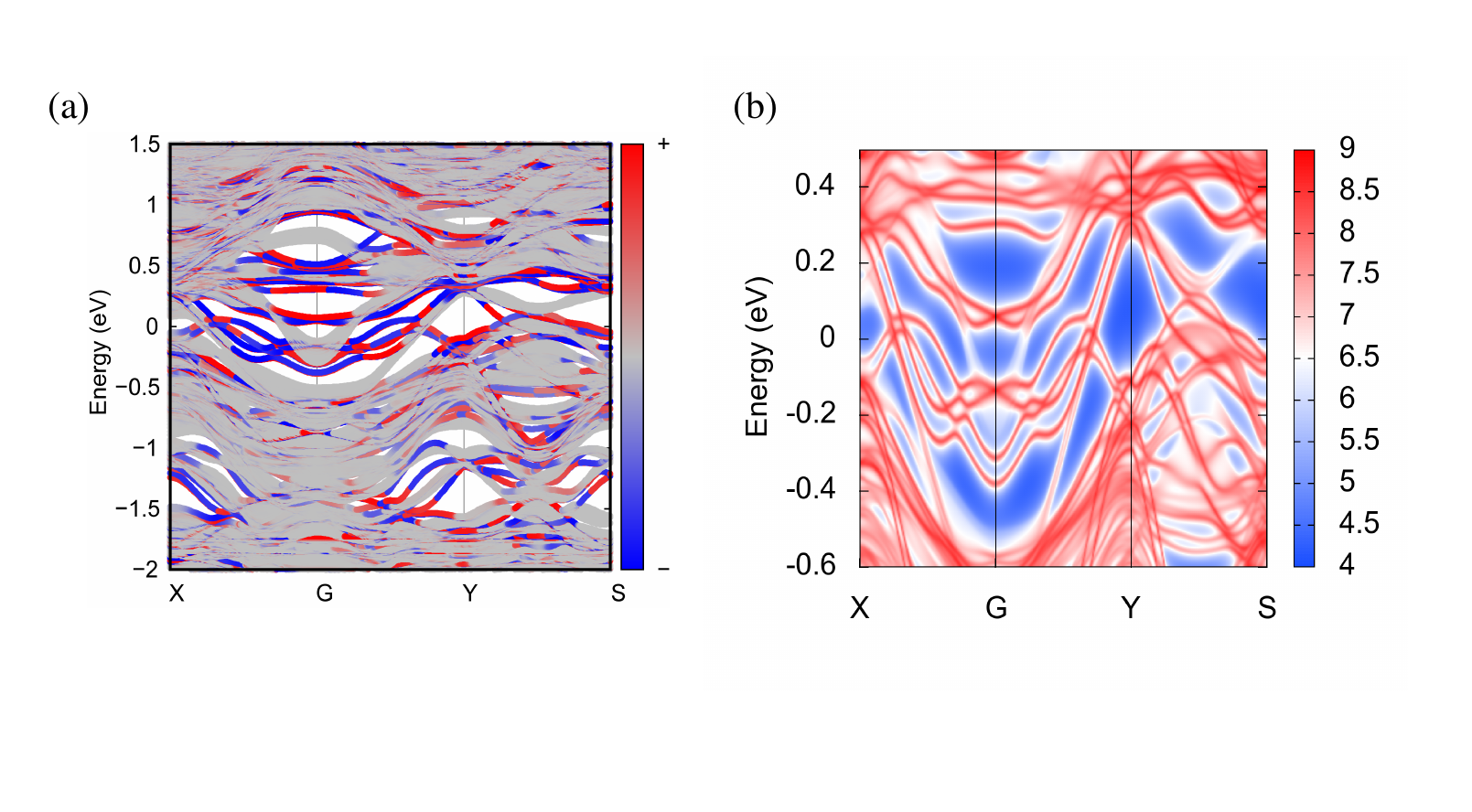}
\caption{
\textbf{Calculated slab electronic structure and upper-surface spectral function of EuTi$_3$Bi$_4$.}
(a) Calculated (001) slab band structure along the surface high-symmetry path X--$\Gamma$--Y--S for the ferromagnetic reference configuration. The color scale indicates the surface weight of the calculated states, with positive and negative values corresponding to stronger weight on the upper and lower surfaces, respectively.
(b) Calculated surface spectral function for the upper surface. The color scale represents the upper-surface spectral weight, with red indicating stronger upper-surface contribution.
}
\label{fig:supp_surface_states}\label{figS14}
\end{figure}

Figure~\ref{fig:supp_surface_states} complements the bulk electronic-structure calculations in the main text with the (001) slab band structure and the upper-surface spectral function. The surface-weight-resolved bands distinguish contributions from the two surfaces. These calculations illustrate the surface electronic structure; they do not establish a quantitative microscopic explanation for the experimentally extracted surface contribution $\sigma_{ij}^{s}$.

\bigskip

\begin{thebibliography}{25}%
\makeatletter
\providecommand \@ifxundefined [1]{%
 \@ifx{#1\undefined}
}%
\providecommand \@ifnum [1]{%
 \ifnum #1\expandafter \@firstoftwo
 \else \expandafter \@secondoftwo
 \fi
}%
\providecommand \@ifx [1]{%
 \ifx #1\expandafter \@firstoftwo
 \else \expandafter \@secondoftwo
 \fi
}%
\providecommand \natexlab [1]{#1}%
\providecommand \enquote  [1]{``#1''}%
\providecommand \bibnamefont  [1]{#1}%
\providecommand \bibfnamefont [1]{#1}%
\providecommand \citenamefont [1]{#1}%
\providecommand \href@noop [0]{\@secondoftwo}%
\providecommand \href [0]{\begingroup \@sanitize@url \@href}%
\providecommand \@href[1]{\@@startlink{#1}\@@href}%
\providecommand \@@href[1]{\endgroup#1\@@endlink}%
\providecommand \@sanitize@url [0]{\catcode `\\12\catcode `\$12\catcode
  `\&12\catcode `\#12\catcode `\^12\catcode `\_12\catcode `\%12\relax}%
\providecommand \@@startlink[1]{}%
\providecommand \@@endlink[0]{}%
\providecommand \url  [0]{\begingroup\@sanitize@url \@url }%
\providecommand \@url [1]{\endgroup\@href {#1}{\urlprefix }}%
\providecommand \urlprefix  [0]{URL }%
\providecommand \Eprint [0]{\href }%
\providecommand \doibase [0]{https://doi.org/}%
\providecommand \selectlanguage [0]{\@gobble}%
\providecommand \bibinfo  [0]{\@secondoftwo}%
\providecommand \bibfield  [0]{\@secondoftwo}%
\providecommand \translation [1]{[#1]}%
\providecommand \BibitemOpen [0]{}%
\providecommand \bibitemStop [0]{}%
\providecommand \bibitemNoStop [0]{.\EOS\space}%
\providecommand \EOS [0]{\spacefactor3000\relax}%
\providecommand \BibitemShut  [1]{\csname bibitem#1\endcsname}%
\let\auto@bib@innerbib\@empty
\bibitem [{\citenamefont {Jungwirth}\ \emph {et~al.}(2002)\citenamefont
  {Jungwirth}, \citenamefont {Niu},\ and\ \citenamefont {MacDonald}}]{PRL_AHE}%
  \BibitemOpen
  \bibfield  {author} {\bibinfo {author} {\bibfnamefont {T.}~\bibnamefont
  {Jungwirth}}, \bibinfo {author} {\bibfnamefont {Q.}~\bibnamefont {Niu}},\
  and\ \bibinfo {author} {\bibfnamefont {A.~H.}\ \bibnamefont {MacDonald}},\
  }\bibfield  {title} {\bibinfo {title} {Anomalous {H}all effect in
  ferromagnetic semiconductors},\ }\href
  {https://doi.org/10.1103/PhysRevLett.88.207208} {\bibfield  {journal}
  {\bibinfo  {journal} {Phys. Rev. Lett.}\ }\textbf {\bibinfo {volume} {88}},\
  \bibinfo {pages} {207208} (\bibinfo {year} {2002})}\BibitemShut {NoStop}%
\bibitem [{\citenamefont {Nagaosa}\ \emph {et~al.}(2010)\citenamefont
  {Nagaosa}, \citenamefont {Sinova}, \citenamefont {Onoda}, \citenamefont
  {MacDonald},\ and\ \citenamefont {Ong}}]{RMP_AHE_Review}%
  \BibitemOpen
  \bibfield  {author} {\bibinfo {author} {\bibfnamefont {N.}~\bibnamefont
  {Nagaosa}}, \bibinfo {author} {\bibfnamefont {J.}~\bibnamefont {Sinova}},
  \bibinfo {author} {\bibfnamefont {S.}~\bibnamefont {Onoda}}, \bibinfo
  {author} {\bibfnamefont {A.~H.}\ \bibnamefont {MacDonald}},\ and\ \bibinfo
  {author} {\bibfnamefont {N.~P.}\ \bibnamefont {Ong}},\ }\bibfield  {title}
  {\bibinfo {title} {Anomalous {H}all effect},\ }\href
  {https://doi.org/10.1103/RevModPhys.82.1539} {\bibfield  {journal} {\bibinfo
  {journal} {Rev. Mod. Phys.}\ }\textbf {\bibinfo {volume} {82}},\ \bibinfo
  {pages} {1539} (\bibinfo {year} {2010})}\BibitemShut {NoStop}%
\bibitem [{\citenamefont {Xiao}\ \emph {et~al.}(2010)\citenamefont {Xiao},
  \citenamefont {Chang},\ and\ \citenamefont {Niu}}]{RMP_Berry}%
  \BibitemOpen
  \bibfield  {author} {\bibinfo {author} {\bibfnamefont {D.}~\bibnamefont
  {Xiao}}, \bibinfo {author} {\bibfnamefont {M.-C.}\ \bibnamefont {Chang}},\
  and\ \bibinfo {author} {\bibfnamefont {Q.}~\bibnamefont {Niu}},\ }\bibfield
  {title} {\bibinfo {title} {Berry phase effects on electronic properties},\
  }\href {https://doi.org/10.1103/RevModPhys.82.1959} {\bibfield  {journal}
  {\bibinfo  {journal} {Rev. Mod. Phys.}\ }\textbf {\bibinfo {volume} {82}},\
  \bibinfo {pages} {1959} (\bibinfo {year} {2010})}\BibitemShut {NoStop}%
\bibitem [{\citenamefont {Yu}\ \emph {et~al.}(2021)\citenamefont {Yu},
  \citenamefont {Wu}, \citenamefont {Wang}, \citenamefont {Lei}, \citenamefont
  {Zhuo}, \citenamefont {Ying},\ and\ \citenamefont {Chen}}]{AHE_CsVSb2}%
  \BibitemOpen
  \bibfield  {author} {\bibinfo {author} {\bibfnamefont {F.~H.}\ \bibnamefont
  {Yu}}, \bibinfo {author} {\bibfnamefont {T.}~\bibnamefont {Wu}}, \bibinfo
  {author} {\bibfnamefont {Z.~Y.}\ \bibnamefont {Wang}}, \bibinfo {author}
  {\bibfnamefont {B.}~\bibnamefont {Lei}}, \bibinfo {author} {\bibfnamefont
  {W.~Z.}\ \bibnamefont {Zhuo}}, \bibinfo {author} {\bibfnamefont {J.~J.}\
  \bibnamefont {Ying}},\ and\ \bibinfo {author} {\bibfnamefont {X.~H.}\
  \bibnamefont {Chen}},\ }\bibfield  {title} {\bibinfo {title} {Concurrence of
  anomalous hall effect and charge density wave in a superconducting
  topological kagome metal},\ }\href
  {https://doi.org/10.1103/PhysRevB.104.L041103} {\bibfield  {journal}
  {\bibinfo  {journal} {Phys. Rev. B}\ }\textbf {\bibinfo {volume} {104}},\
  \bibinfo {pages} {L041103} (\bibinfo {year} {2021})}\BibitemShut {NoStop}%
\bibitem [{\citenamefont {Yang}\ \emph {et~al.}(2020)\citenamefont {Yang},
  \citenamefont {Wang}, \citenamefont {Ortiz}, \citenamefont {Liu},
  \citenamefont {Gayles}, \citenamefont {Derunova}, \citenamefont
  {Gonzalez-Hernandez}, \citenamefont {Šmejkal}, \citenamefont {Chen},
  \citenamefont {Parkin}, \citenamefont {Wilson}, \citenamefont {Toberer},
  \citenamefont {McQueen},\ and\ \citenamefont {Ali}}]{ANE_CsVSb}%
  \BibitemOpen
  \bibfield  {author} {\bibinfo {author} {\bibfnamefont {S.-Y.}\ \bibnamefont
  {Yang}}, \bibinfo {author} {\bibfnamefont {Y.}~\bibnamefont {Wang}}, \bibinfo
  {author} {\bibfnamefont {B.~R.}\ \bibnamefont {Ortiz}}, \bibinfo {author}
  {\bibfnamefont {D.}~\bibnamefont {Liu}}, \bibinfo {author} {\bibfnamefont
  {J.}~\bibnamefont {Gayles}}, \bibinfo {author} {\bibfnamefont
  {E.}~\bibnamefont {Derunova}}, \bibinfo {author} {\bibfnamefont
  {R.}~\bibnamefont {Gonzalez-Hernandez}}, \bibinfo {author} {\bibfnamefont
  {L.}~\bibnamefont {Šmejkal}}, \bibinfo {author} {\bibfnamefont
  {Y.}~\bibnamefont {Chen}}, \bibinfo {author} {\bibfnamefont {S.~S.~P.}\
  \bibnamefont {Parkin}}, \bibinfo {author} {\bibfnamefont {S.~D.}\
  \bibnamefont {Wilson}}, \bibinfo {author} {\bibfnamefont {E.~S.}\
  \bibnamefont {Toberer}}, \bibinfo {author} {\bibfnamefont {T.}~\bibnamefont
  {McQueen}},\ and\ \bibinfo {author} {\bibfnamefont {M.~N.}\ \bibnamefont
  {Ali}},\ }\bibfield  {title} {\bibinfo {title} {Giant, unconventional
  anomalous {H}all effect in the metallic frustrated magnet candidate,
  {K}{V}$_3${S}b$_5$},\ }\href {https://doi.org/10.1126/sciadv.abb6003}
  {\bibfield  {journal} {\bibinfo  {journal} {Science Advances}\ }\textbf
  {\bibinfo {volume} {6}},\ \bibinfo {pages} {eabb6003} (\bibinfo {year}
  {2020})}\BibitemShut {NoStop}%
\bibitem [{\citenamefont {Lin}\ and\ \citenamefont
  {Ni}(2019)}]{FGT_AHE_Layer1}%
  \BibitemOpen
  \bibfield  {author} {\bibinfo {author} {\bibfnamefont {X.}~\bibnamefont
  {Lin}}\ and\ \bibinfo {author} {\bibfnamefont {J.}~\bibnamefont {Ni}},\
  }\bibfield  {title} {\bibinfo {title} {Layer-dependent intrinsic anomalous
  {H}all effect in {F}e$_3${G}e{T}e$_2$},\ }\href
  {https://doi.org/10.1103/PhysRevB.100.085403} {\bibfield  {journal} {\bibinfo
   {journal} {Phys. Rev. B}\ }\textbf {\bibinfo {volume} {100}},\ \bibinfo
  {pages} {085403} (\bibinfo {year} {2019})}\BibitemShut {NoStop}%
\bibitem [{\citenamefont {Kim}\ \emph {et~al.}(2018)\citenamefont {Kim},
  \citenamefont {Seo}, \citenamefont {Lee}, \citenamefont {Ko}, \citenamefont
  {Kim}, \citenamefont {Jang}, \citenamefont {Ok}, \citenamefont {Lee},
  \citenamefont {Jo}, \citenamefont {Kang}, \citenamefont {Shim}, \citenamefont
  {Kim}, \citenamefont {Yeom}, \citenamefont {Min}, \citenamefont {Yang},\ and\
  \citenamefont {Kim}}]{FGT_AHE_LAYER}%
  \BibitemOpen
  \bibfield  {author} {\bibinfo {author} {\bibfnamefont {K.}~\bibnamefont
  {Kim}}, \bibinfo {author} {\bibfnamefont {J.}~\bibnamefont {Seo}}, \bibinfo
  {author} {\bibfnamefont {E.}~\bibnamefont {Lee}}, \bibinfo {author}
  {\bibfnamefont {K.-T.}\ \bibnamefont {Ko}}, \bibinfo {author} {\bibfnamefont
  {B.}~\bibnamefont {Kim}}, \bibinfo {author} {\bibfnamefont {B.~G.}\
  \bibnamefont {Jang}}, \bibinfo {author} {\bibfnamefont {J.~M.}\ \bibnamefont
  {Ok}}, \bibinfo {author} {\bibfnamefont {J.}~\bibnamefont {Lee}}, \bibinfo
  {author} {\bibfnamefont {Y.}~\bibnamefont {Jo}}, \bibinfo {author}
  {\bibfnamefont {W.}~\bibnamefont {Kang}}, \bibinfo {author} {\bibfnamefont
  {J.}~\bibnamefont {Shim}}, \bibinfo {author} {\bibfnamefont {C.}~\bibnamefont
  {Kim}}, \bibinfo {author} {\bibfnamefont {H.}~\bibnamefont {Yeom}}, \bibinfo
  {author} {\bibfnamefont {B.}~\bibnamefont {Min}}, \bibinfo {author}
  {\bibfnamefont {B.-J.}\ \bibnamefont {Yang}},\ and\ \bibinfo {author}
  {\bibfnamefont {J.-S.}\ \bibnamefont {Kim}},\ }\bibfield  {title} {\bibinfo
  {title} {Large anomalous {H}all current induced by topological nodal lines in
  a ferromagnetic van der {W}aals semimetal},\ }\href
  {https://doi.org/10.1038/s41563-018-0132-3} {\bibfield  {journal} {\bibinfo
  {journal} {Nature Materials}\ }\textbf {\bibinfo {volume} {17}} (\bibinfo
  {year} {2018})}\BibitemShut {NoStop}%
\bibitem [{\citenamefont {Liu}\ \emph {et~al.}(2018)\citenamefont {Liu},
  \citenamefont {Stavitski}, \citenamefont {Attenkofer},\ and\ \citenamefont
  {Petrovic}}]{PRB_FGT_Layer}%
  \BibitemOpen
  \bibfield  {author} {\bibinfo {author} {\bibfnamefont {Y.}~\bibnamefont
  {Liu}}, \bibinfo {author} {\bibfnamefont {E.}~\bibnamefont {Stavitski}},
  \bibinfo {author} {\bibfnamefont {K.}~\bibnamefont {Attenkofer}},\ and\
  \bibinfo {author} {\bibfnamefont {C.}~\bibnamefont {Petrovic}},\ }\bibfield
  {title} {\bibinfo {title} {Anomalous hall effect in the van der waals bonded
  ferromagnet {F}e$_{3-x}${G}e{T}e$_2$},\ }\bibfield  {journal} {\bibinfo
  {journal} {Physical Review B}\ }\textbf {\bibinfo {volume} {97}},\ \href
  {https://doi.org/10.1103/PhysRevB.97.165415} {10.1103/PhysRevB.97.165415}
  (\bibinfo {year} {2018})\BibitemShut {NoStop}%
\bibitem [{\citenamefont {Attias}\ \emph {et~al.}(2024)\citenamefont {Attias},
  \citenamefont {Levchenko},\ and\ \citenamefont
  {Khodas}}]{PRB_AHE_LAYER_FeSb}%
  \BibitemOpen
  \bibfield  {author} {\bibinfo {author} {\bibfnamefont {L.}~\bibnamefont
  {Attias}}, \bibinfo {author} {\bibfnamefont {A.}~\bibnamefont {Levchenko}},\
  and\ \bibinfo {author} {\bibfnamefont {M.}~\bibnamefont {Khodas}},\
  }\bibfield  {title} {\bibinfo {title} {Intrinsic anomalous {H}all effect in
  altermagnets},\ }\href {https://doi.org/10.1103/PhysRevB.110.094425}
  {\bibfield  {journal} {\bibinfo  {journal} {Phys. Rev. B}\ }\textbf {\bibinfo
  {volume} {110}},\ \bibinfo {pages} {094425} (\bibinfo {year}
  {2024})}\BibitemShut {NoStop}%
\bibitem [{\citenamefont {Dong}\ \emph {et~al.}(2024)\citenamefont {Dong},
  \citenamefont {Jia}, \citenamefont {Ji}, \citenamefont {Li},\ and\
  \citenamefont {Zhang}}]{MnPSe3_AVHE_LAYER}%
  \BibitemOpen
  \bibfield  {author} {\bibinfo {author} {\bibfnamefont {X.-j.}\ \bibnamefont
  {Dong}}, \bibinfo {author} {\bibfnamefont {K.}~\bibnamefont {Jia}}, \bibinfo
  {author} {\bibfnamefont {W.-x.}\ \bibnamefont {Ji}}, \bibinfo {author}
  {\bibfnamefont {S.-s.}\ \bibnamefont {Li}},\ and\ \bibinfo {author}
  {\bibfnamefont {C.-W.}\ \bibnamefont {Zhang}},\ }\bibfield  {title} {\bibinfo
  {title} {Realization of dual anomalous valley {H}all effect in
  antiferromagnetic {H}f{N}$_2$/{M}n{P}{S}e$_3$ heterostructure},\ }\href
  {https://doi.org/10.1021/acsaelm.3c01032} {\bibfield  {journal} {\bibinfo
  {journal} {ACS Applied Electronic Materials}\ }\textbf {\bibinfo {volume}
  {6}},\ \bibinfo {pages} {679} (\bibinfo {year} {2024})}\BibitemShut {NoStop}%
\bibitem [{\citenamefont {Li}\ \emph {et~al.}(2022)\citenamefont {Li},
  \citenamefont {Rashetnia}, \citenamefont {Lohmann}, \citenamefont {Koo},
  \citenamefont {Xu}, \citenamefont {Zhang}, \citenamefont {Watanabe},
  \citenamefont {Taniguchi}, \citenamefont {Jia}, \citenamefont {Chen},
  \citenamefont {Yan}, \citenamefont {Cui},\ and\ \citenamefont
  {Shi}}]{NC_QSH_Layer}%
  \BibitemOpen
  \bibfield  {author} {\bibinfo {author} {\bibfnamefont {J.}~\bibnamefont
  {Li}}, \bibinfo {author} {\bibfnamefont {M.}~\bibnamefont {Rashetnia}},
  \bibinfo {author} {\bibfnamefont {M.}~\bibnamefont {Lohmann}}, \bibinfo
  {author} {\bibfnamefont {J.}~\bibnamefont {Koo}}, \bibinfo {author}
  {\bibfnamefont {Y.}~\bibnamefont {Xu}}, \bibinfo {author} {\bibfnamefont
  {X.}~\bibnamefont {Zhang}}, \bibinfo {author} {\bibfnamefont
  {K.}~\bibnamefont {Watanabe}}, \bibinfo {author} {\bibfnamefont
  {T.}~\bibnamefont {Taniguchi}}, \bibinfo {author} {\bibfnamefont
  {S.}~\bibnamefont {Jia}}, \bibinfo {author} {\bibfnamefont {X.}~\bibnamefont
  {Chen}}, \bibinfo {author} {\bibfnamefont {B.}~\bibnamefont {Yan}}, \bibinfo
  {author} {\bibfnamefont {Y.-T.}\ \bibnamefont {Cui}},\ and\ \bibinfo {author}
  {\bibfnamefont {J.}~\bibnamefont {Shi}},\ }\bibfield  {title} {\bibinfo
  {title} {Proximity-magnetized quantum spin hall insulator: monolayer 1t’
  {W}{T}e$_2$/{C}r$_2${G}e$_2${T}e$_6$},\ }\href
  {https://doi.org/10.1038/s41467-022-32808-w} {\bibfield  {journal} {\bibinfo
  {journal} {Nature Communications}\ }\textbf {\bibinfo {volume} {13}},\
  \bibinfo {pages} {5134} (\bibinfo {year} {2022})}\BibitemShut {NoStop}%
\bibitem [{\citenamefont {Zhang}\ \emph {et~al.}(2020)\citenamefont {Zhang},
  \citenamefont {Wang}, \citenamefont {Huang}, \citenamefont {Liu},
  \citenamefont {Hu}, \citenamefont {Feng}, \citenamefont {Lei}, \citenamefont
  {Gu}, \citenamefont {Yang}, \citenamefont {Liu}, \citenamefont {Xiang},\ and\
  \citenamefont {Lu}}]{MnPS3_LAYER_AHE}%
  \BibitemOpen
  \bibfield  {author} {\bibinfo {author} {\bibfnamefont {Y.}~\bibnamefont
  {Zhang}}, \bibinfo {author} {\bibfnamefont {W.}~\bibnamefont {Wang}},
  \bibinfo {author} {\bibfnamefont {M.}~\bibnamefont {Huang}}, \bibinfo
  {author} {\bibfnamefont {P.}~\bibnamefont {Liu}}, \bibinfo {author}
  {\bibfnamefont {G.}~\bibnamefont {Hu}}, \bibinfo {author} {\bibfnamefont
  {C.}~\bibnamefont {Feng}}, \bibinfo {author} {\bibfnamefont {X.}~\bibnamefont
  {Lei}}, \bibinfo {author} {\bibfnamefont {M.}~\bibnamefont {Gu}}, \bibinfo
  {author} {\bibfnamefont {H.}~\bibnamefont {Yang}}, \bibinfo {author}
  {\bibfnamefont {K.}~\bibnamefont {Liu}}, \bibinfo {author} {\bibfnamefont
  {B.}~\bibnamefont {Xiang}},\ and\ \bibinfo {author} {\bibfnamefont
  {Y.}~\bibnamefont {Lu}},\ }\bibfield  {title} {\bibinfo {title} {Mn{P}{S}$_3$
  spin-flop transition-induced anomalous {H}all effect in graphite flake via
  van der {W}aals proximity coupling},\ }\href
  {https://doi.org/10.1039/D0NR05314G} {\bibfield  {journal} {\bibinfo
  {journal} {Nanoscale}\ }\textbf {\bibinfo {volume} {12}},\ \bibinfo {pages}
  {23266} (\bibinfo {year} {2020})}\BibitemShut {NoStop}%
\bibitem [{\citenamefont {Nawwar}\ \emph {et~al.}(2025)\citenamefont {Nawwar},
  \citenamefont {Neumann}, \citenamefont {Wen}, \citenamefont {Mertig},
  \citenamefont {Mook},\ and\ \citenamefont {Heremans}}]{MnPS3_LAYER_THE}%
  \BibitemOpen
  \bibfield  {author} {\bibinfo {author} {\bibfnamefont {M.}~\bibnamefont
  {Nawwar}}, \bibinfo {author} {\bibfnamefont {R.~R.}\ \bibnamefont {Neumann}},
  \bibinfo {author} {\bibfnamefont {J.}~\bibnamefont {Wen}}, \bibinfo {author}
  {\bibfnamefont {I.}~\bibnamefont {Mertig}}, \bibinfo {author} {\bibfnamefont
  {A.}~\bibnamefont {Mook}},\ and\ \bibinfo {author} {\bibfnamefont {J.~P.}\
  \bibnamefont {Heremans}},\ }\bibfield  {title} {\bibinfo {title} {Large
  thermal {H}all effect in mn{P}{S}$_3$},\ }\href
  {https://doi.org/10.1088/1361-6633/adf916} {\bibfield  {journal} {\bibinfo
  {journal} {Reports on Progress in Physics}\ }\textbf {\bibinfo {volume}
  {88}},\ \bibinfo {pages} {080503} (\bibinfo {year} {2025})}\BibitemShut
  {NoStop}%
\bibitem [{\citenamefont {Reichlova}\ \emph {et~al.}(2024)\citenamefont
  {Reichlova}, \citenamefont {Lopes~Seeger}, \citenamefont
  {González-Hernández}, \citenamefont {Kounta}, \citenamefont {Schlitz},
  \citenamefont {Kriegner}, \citenamefont {Ritzinger}, \citenamefont {Lammel},
  \citenamefont {Leiviskä}, \citenamefont {Birk~Hellenes}, \citenamefont
  {Olejník}, \citenamefont {Petřiček}, \citenamefont {Doležal},
  \citenamefont {Horak}, \citenamefont {Schmoranzerova}, \citenamefont
  {Badura}, \citenamefont {Bertaina}, \citenamefont {Thomas}, \citenamefont
  {Baltz}, \citenamefont {Michez}, \citenamefont {Sinova}, \citenamefont
  {Goennenwein}, \citenamefont {Jungwirth},\ and\ \citenamefont
  {Šmejkal}}]{Alt_AHE_MnSi}%
  \BibitemOpen
  \bibfield  {author} {\bibinfo {author} {\bibfnamefont {H.}~\bibnamefont
  {Reichlova}}, \bibinfo {author} {\bibfnamefont {R.}~\bibnamefont
  {Lopes~Seeger}}, \bibinfo {author} {\bibfnamefont {R.}~\bibnamefont
  {González-Hernández}}, \bibinfo {author} {\bibfnamefont {I.}~\bibnamefont
  {Kounta}}, \bibinfo {author} {\bibfnamefont {R.}~\bibnamefont {Schlitz}},
  \bibinfo {author} {\bibfnamefont {D.}~\bibnamefont {Kriegner}}, \bibinfo
  {author} {\bibfnamefont {P.}~\bibnamefont {Ritzinger}}, \bibinfo {author}
  {\bibfnamefont {M.}~\bibnamefont {Lammel}}, \bibinfo {author} {\bibfnamefont
  {M.}~\bibnamefont {Leiviskä}}, \bibinfo {author} {\bibfnamefont
  {A.}~\bibnamefont {Birk~Hellenes}}, \bibinfo {author} {\bibfnamefont
  {K.}~\bibnamefont {Olejník}}, \bibinfo {author} {\bibfnamefont
  {V.}~\bibnamefont {Petřiček}}, \bibinfo {author} {\bibfnamefont
  {P.}~\bibnamefont {Doležal}}, \bibinfo {author} {\bibfnamefont
  {L.}~\bibnamefont {Horak}}, \bibinfo {author} {\bibfnamefont
  {E.}~\bibnamefont {Schmoranzerova}}, \bibinfo {author} {\bibfnamefont
  {A.}~\bibnamefont {Badura}}, \bibinfo {author} {\bibfnamefont
  {S.}~\bibnamefont {Bertaina}}, \bibinfo {author} {\bibfnamefont
  {A.}~\bibnamefont {Thomas}}, \bibinfo {author} {\bibfnamefont
  {V.}~\bibnamefont {Baltz}}, \bibinfo {author} {\bibfnamefont
  {L.}~\bibnamefont {Michez}}, \bibinfo {author} {\bibfnamefont
  {J.}~\bibnamefont {Sinova}}, \bibinfo {author} {\bibfnamefont {S.~T.~B.}\
  \bibnamefont {Goennenwein}}, \bibinfo {author} {\bibfnamefont
  {T.}~\bibnamefont {Jungwirth}},\ and\ \bibinfo {author} {\bibfnamefont
  {L.}~\bibnamefont {Šmejkal}},\ }\bibfield  {title} {\bibinfo {title}
  {Observation of a spontaneous anomalous {H}all response in the
  {M}n$_5${S}i$_3$ d-wave altermagnet candidate},\ }\href
  {https://doi.org/10.1038/s41467-024-48493-w} {\bibfield  {journal} {\bibinfo
  {journal} {Nature Communications}\ }\textbf {\bibinfo {volume} {15}},\
  \bibinfo {pages} {4961} (\bibinfo {year} {2024})}\BibitemShut {NoStop}%
\bibitem [{\citenamefont {Fei}\ \emph {et~al.}(2018)\citenamefont {Fei},
  \citenamefont {Huang}, \citenamefont {Malinowski}, \citenamefont {Wang},
  \citenamefont {Song}, \citenamefont {Sanchez}, \citenamefont {Yao},
  \citenamefont {Xiao}, \citenamefont {Zhu}, \citenamefont {May}, \citenamefont
  {Wu}, \citenamefont {Cobden}, \citenamefont {Chu},\ and\ \citenamefont
  {Xu}}]{Fei2018_FGT_2D}%
  \BibitemOpen
  \bibfield  {author} {\bibinfo {author} {\bibfnamefont {Z.}~\bibnamefont
  {Fei}}, \bibinfo {author} {\bibfnamefont {B.}~\bibnamefont {Huang}}, \bibinfo
  {author} {\bibfnamefont {P.}~\bibnamefont {Malinowski}}, \bibinfo {author}
  {\bibfnamefont {W.}~\bibnamefont {Wang}}, \bibinfo {author} {\bibfnamefont
  {T.}~\bibnamefont {Song}}, \bibinfo {author} {\bibfnamefont {J.}~\bibnamefont
  {Sanchez}}, \bibinfo {author} {\bibfnamefont {W.}~\bibnamefont {Yao}},
  \bibinfo {author} {\bibfnamefont {D.}~\bibnamefont {Xiao}}, \bibinfo {author}
  {\bibfnamefont {X.}~\bibnamefont {Zhu}}, \bibinfo {author} {\bibfnamefont
  {A.~F.}\ \bibnamefont {May}}, \bibinfo {author} {\bibfnamefont
  {W.}~\bibnamefont {Wu}}, \bibinfo {author} {\bibfnamefont {D.~H.}\
  \bibnamefont {Cobden}}, \bibinfo {author} {\bibfnamefont {J.-H.}\
  \bibnamefont {Chu}},\ and\ \bibinfo {author} {\bibfnamefont {X.}~\bibnamefont
  {Xu}},\ }\bibfield  {title} {\bibinfo {title} {Two-dimensional itinerant
  ferromagnetism in atomically thin {F}e$_3${G}e{T}e$_2$},\ }\href
  {https://doi.org/10.1038/s41563-018-0149-7} {\bibfield  {journal} {\bibinfo
  {journal} {Nature Materials}\ }\textbf {\bibinfo {volume} {17}},\ \bibinfo
  {pages} {778} (\bibinfo {year} {2018})}\BibitemShut {NoStop}%
\bibitem [{\citenamefont {Zhao}\ \emph {et~al.}(2021)\citenamefont {Zhao},
  \citenamefont {Zhou}, \citenamefont {Wang}, \citenamefont {Wang},
  \citenamefont {Song}, \citenamefont {Ovchinnikov}, \citenamefont {Yi},
  \citenamefont {Mei}, \citenamefont {Wang}, \citenamefont {Chan},
  \citenamefont {Liu}, \citenamefont {Xu},\ and\ \citenamefont
  {Chang}}]{Zhao2021_MnBi2Te4_AHE}%
  \BibitemOpen
  \bibfield  {author} {\bibinfo {author} {\bibfnamefont {Y.-F.}\ \bibnamefont
  {Zhao}}, \bibinfo {author} {\bibfnamefont {L.-J.}\ \bibnamefont {Zhou}},
  \bibinfo {author} {\bibfnamefont {F.}~\bibnamefont {Wang}}, \bibinfo {author}
  {\bibfnamefont {G.}~\bibnamefont {Wang}}, \bibinfo {author} {\bibfnamefont
  {T.}~\bibnamefont {Song}}, \bibinfo {author} {\bibfnamefont {D.}~\bibnamefont
  {Ovchinnikov}}, \bibinfo {author} {\bibfnamefont {H.}~\bibnamefont {Yi}},
  \bibinfo {author} {\bibfnamefont {R.}~\bibnamefont {Mei}}, \bibinfo {author}
  {\bibfnamefont {K.}~\bibnamefont {Wang}}, \bibinfo {author} {\bibfnamefont
  {M.~H.~W.}\ \bibnamefont {Chan}}, \bibinfo {author} {\bibfnamefont {C.-X.}\
  \bibnamefont {Liu}}, \bibinfo {author} {\bibfnamefont {X.}~\bibnamefont
  {Xu}},\ and\ \bibinfo {author} {\bibfnamefont {C.-Z.}\ \bibnamefont
  {Chang}},\ }\bibfield  {title} {\bibinfo {title} {Even--odd layer-dependent
  anomalous {H}all effect in topological magnet {M}n{B}i$_2${T}e$_4$ thin
  films},\ }\href {https://doi.org/10.1021/acs.nanolett.1c02493} {\bibfield
  {journal} {\bibinfo  {journal} {Nano Letters}\ }\textbf {\bibinfo {volume}
  {21}},\ \bibinfo {pages} {7691} (\bibinfo {year} {2021})}\BibitemShut
  {NoStop}%
\bibitem [{\citenamefont {Shu}\ \emph {et~al.}(2025)\citenamefont {Shu},
  \citenamefont {Mi}, \citenamefont {Wei}, \citenamefont {Tao}, \citenamefont
  {Wang}, \citenamefont {Chai}, \citenamefont {Ma}, \citenamefont {Yang},\ and\
  \citenamefont {He}}]{ETB1}%
  \BibitemOpen
  \bibfield  {author} {\bibinfo {author} {\bibfnamefont {Y.}~\bibnamefont
  {Shu}}, \bibinfo {author} {\bibfnamefont {X.}~\bibnamefont {Mi}}, \bibinfo
  {author} {\bibfnamefont {Y.}~\bibnamefont {Wei}}, \bibinfo {author}
  {\bibfnamefont {S.}~\bibnamefont {Tao}}, \bibinfo {author} {\bibfnamefont
  {A.}~\bibnamefont {Wang}}, \bibinfo {author} {\bibfnamefont {Y.}~\bibnamefont
  {Chai}}, \bibinfo {author} {\bibfnamefont {D.}~\bibnamefont {Ma}}, \bibinfo
  {author} {\bibfnamefont {X.}~\bibnamefont {Yang}},\ and\ \bibinfo {author}
  {\bibfnamefont {M.}~\bibnamefont {He}},\ }\bibfield  {title} {\bibinfo
  {title} {Complex magnetotransport in the paramagnetic state of the magnetic
  kagome metal {E}u{T}i$_3${B}i$_4$},\ }\href
  {https://doi.org/10.1103/PhysRevB.111.155103} {\bibfield  {journal} {\bibinfo
   {journal} {Phys. Rev. B}\ }\textbf {\bibinfo {volume} {111}},\ \bibinfo
  {pages} {155103} (\bibinfo {year} {2025})}\BibitemShut {NoStop}%
\bibitem [{\citenamefont {Chen}\ \emph {et~al.}(2026)\citenamefont {Chen},
  \citenamefont {Yuan}, \citenamefont {Xi}, \citenamefont {Xue}, \citenamefont
  {Sun}, \citenamefont {Zhang}, \citenamefont {Du}, \citenamefont {Ning},
  \citenamefont {Hu}, \citenamefont {Miao}, \citenamefont {Yang}, \citenamefont
  {Yi}, \citenamefont {Chen}, \citenamefont {Liu}, \citenamefont {Liu},
  \citenamefont {Guan}, \citenamefont {Li}, \citenamefont {Wang}, \citenamefont
  {Liu}, \citenamefont {Guo}, \citenamefont {Zheng},\ and\ \citenamefont
  {Jia}}]{ETB2}%
  \BibitemOpen
  \bibfield  {author} {\bibinfo {author} {\bibfnamefont {X.-S.}\ \bibnamefont
  {Chen}}, \bibinfo {author} {\bibfnamefont {J.}~\bibnamefont {Yuan}}, \bibinfo
  {author} {\bibfnamefont {R.-J.}\ \bibnamefont {Xi}}, \bibinfo {author}
  {\bibfnamefont {S.-S.}\ \bibnamefont {Xue}}, \bibinfo {author} {\bibfnamefont
  {J.-C.}\ \bibnamefont {Sun}}, \bibinfo {author} {\bibfnamefont
  {Y.}~\bibnamefont {Zhang}}, \bibinfo {author} {\bibfnamefont
  {X.}~\bibnamefont {Du}}, \bibinfo {author} {\bibfnamefont {X.-H.}\
  \bibnamefont {Ning}}, \bibinfo {author} {\bibfnamefont {P.-Y.}\ \bibnamefont
  {Hu}}, \bibinfo {author} {\bibfnamefont {T.-W.}\ \bibnamefont {Miao}},
  \bibinfo {author} {\bibfnamefont {H.}~\bibnamefont {Yang}}, \bibinfo {author}
  {\bibfnamefont {H.-M.}\ \bibnamefont {Yi}}, \bibinfo {author} {\bibfnamefont
  {W.-J.}\ \bibnamefont {Chen}}, \bibinfo {author} {\bibfnamefont {X.-X.}\
  \bibnamefont {Liu}}, \bibinfo {author} {\bibfnamefont {L.}~\bibnamefont
  {Liu}}, \bibinfo {author} {\bibfnamefont {D.-D.}\ \bibnamefont {Guan}},
  \bibinfo {author} {\bibfnamefont {Y.-Y.}\ \bibnamefont {Li}}, \bibinfo
  {author} {\bibfnamefont {S.-Y.}\ \bibnamefont {Wang}}, \bibinfo {author}
  {\bibfnamefont {C.-H.}\ \bibnamefont {Liu}}, \bibinfo {author} {\bibfnamefont
  {Y.-F.}\ \bibnamefont {Guo}}, \bibinfo {author} {\bibfnamefont
  {H.}~\bibnamefont {Zheng}},\ and\ \bibinfo {author} {\bibfnamefont {J.-F.}\
  \bibnamefont {Jia}},\ }\bibfield  {title} {\bibinfo {title} {Scanning
  tunneling microscopy and spectroscopy study of the {K}agome metal
  {E}u{T}i$_3${B}i$_4$},\ }\href@noop {} {\bibfield  {journal} {\bibinfo
  {journal} {Chinese Physics B}\ } (\bibinfo {year} {2026})}\BibitemShut
  {NoStop}%
\bibitem [{\citenamefont {Guo}\ \emph {et~al.}(2024)\citenamefont {Guo},
  \citenamefont {Zhou}, \citenamefont {Ding}, \citenamefont {Qu}, \citenamefont
  {Liu}, \citenamefont {Du}, \citenamefont {Zhang}, \citenamefont {Li},
  \citenamefont {Zhang}, \citenamefont {Zhou}, \citenamefont {Qi},
  \citenamefont {Cui}, \citenamefont {Zhang}, \citenamefont {Guo},
  \citenamefont {Wang}, \citenamefont {Fei}, \citenamefont {Huang},
  \citenamefont {Qian}, \citenamefont {Shen}, \citenamefont {Song},
  \citenamefont {Weng},\ and\ \citenamefont {Song}}]{ETB3}%
  \BibitemOpen
  \bibfield  {author} {\bibinfo {author} {\bibfnamefont {J.}~\bibnamefont
  {Guo}}, \bibinfo {author} {\bibfnamefont {L.}~\bibnamefont {Zhou}}, \bibinfo
  {author} {\bibfnamefont {J.}~\bibnamefont {Ding}}, \bibinfo {author}
  {\bibfnamefont {G.}~\bibnamefont {Qu}}, \bibinfo {author} {\bibfnamefont
  {Z.}~\bibnamefont {Liu}}, \bibinfo {author} {\bibfnamefont {Y.}~\bibnamefont
  {Du}}, \bibinfo {author} {\bibfnamefont {H.}~\bibnamefont {Zhang}}, \bibinfo
  {author} {\bibfnamefont {J.}~\bibnamefont {Li}}, \bibinfo {author}
  {\bibfnamefont {Y.}~\bibnamefont {Zhang}}, \bibinfo {author} {\bibfnamefont
  {F.}~\bibnamefont {Zhou}}, \bibinfo {author} {\bibfnamefont {W.}~\bibnamefont
  {Qi}}, \bibinfo {author} {\bibfnamefont {M.}~\bibnamefont {Cui}}, \bibinfo
  {author} {\bibfnamefont {Y.}~\bibnamefont {Zhang}}, \bibinfo {author}
  {\bibfnamefont {F.}~\bibnamefont {Guo}}, \bibinfo {author} {\bibfnamefont
  {T.}~\bibnamefont {Wang}}, \bibinfo {author} {\bibfnamefont {F.}~\bibnamefont
  {Fei}}, \bibinfo {author} {\bibfnamefont {Y.}~\bibnamefont {Huang}}, \bibinfo
  {author} {\bibfnamefont {T.}~\bibnamefont {Qian}}, \bibinfo {author}
  {\bibfnamefont {D.}~\bibnamefont {Shen}}, \bibinfo {author} {\bibfnamefont
  {Y.}~\bibnamefont {Song}}, \bibinfo {author} {\bibfnamefont {H.}~\bibnamefont
  {Weng}},\ and\ \bibinfo {author} {\bibfnamefont {F.}~\bibnamefont {Song}},\
  }\bibfield  {title} {\bibinfo {title} {Tunable magnetism and band structure
  in kagome materials {R}e{T}i$_3${B}i$_4$ family with weak interlayer
  interactions},\ }\href {https://doi.org/10.1016/j.scib.2024.06.036}
  {\bibfield  {journal} {\bibinfo  {journal} {Science Bulletin}\ }\textbf
  {\bibinfo {volume} {69}},\ \bibinfo {pages} {2660} (\bibinfo {year}
  {2024})}\BibitemShut {NoStop}%
\bibitem [{\citenamefont {Chen}\ \emph {et~al.}(2024)\citenamefont {Chen},
  \citenamefont {Zhou}, \citenamefont {Zhang}, \citenamefont {Ji},
  \citenamefont {Liao}, \citenamefont {Ji}, \citenamefont {Li}, \citenamefont
  {Guo}, \citenamefont {Shen}, \citenamefont {Yu}, \citenamefont {Yu},
  \citenamefont {Weng},\ and\ \citenamefont {Wang}}]{ETB4}%
  \BibitemOpen
  \bibfield  {author} {\bibinfo {author} {\bibfnamefont {L.}~\bibnamefont
  {Chen}}, \bibinfo {author} {\bibfnamefont {Y.}~\bibnamefont {Zhou}}, \bibinfo
  {author} {\bibfnamefont {H.}~\bibnamefont {Zhang}}, \bibinfo {author}
  {\bibfnamefont {X.}~\bibnamefont {Ji}}, \bibinfo {author} {\bibfnamefont
  {K.}~\bibnamefont {Liao}}, \bibinfo {author} {\bibfnamefont {Y.}~\bibnamefont
  {Ji}}, \bibinfo {author} {\bibfnamefont {Y.}~\bibnamefont {Li}}, \bibinfo
  {author} {\bibfnamefont {Z.}~\bibnamefont {Guo}}, \bibinfo {author}
  {\bibfnamefont {X.}~\bibnamefont {Shen}}, \bibinfo {author} {\bibfnamefont
  {R.}~\bibnamefont {Yu}}, \bibinfo {author} {\bibfnamefont {X.}~\bibnamefont
  {Yu}}, \bibinfo {author} {\bibfnamefont {H.}~\bibnamefont {Weng}},\ and\
  \bibinfo {author} {\bibfnamefont {G.}~\bibnamefont {Wang}},\ }\bibfield
  {title} {\bibinfo {title} {Tunable magnetism in titanium-based {k}agome
  metals by rare-earth engineering and high pressure},\ }\href
  {https://doi.org/10.1038/s43246-024-00513-4} {\bibfield  {journal} {\bibinfo
  {journal} {Communications Materials}\ }\textbf {\bibinfo {volume} {5}},\
  \bibinfo {pages} {73} (\bibinfo {year} {2024})}\BibitemShut {NoStop}%
\bibitem [{\citenamefont {Ortiz}\ \emph {et~al.}(2023)\citenamefont {Ortiz},
  \citenamefont {Miao}, \citenamefont {Parker}, \citenamefont {Yang},
  \citenamefont {Samolyuk}, \citenamefont {Clements}, \citenamefont
  {Rajapitamahuni}, \citenamefont {Yilmaz}, \citenamefont {Vescovo},
  \citenamefont {Yan}, \citenamefont {May},\ and\ \citenamefont
  {McGuire}}]{ETB5}%
  \BibitemOpen
  \bibfield  {author} {\bibinfo {author} {\bibfnamefont {B.~R.}\ \bibnamefont
  {Ortiz}}, \bibinfo {author} {\bibfnamefont {H.}~\bibnamefont {Miao}},
  \bibinfo {author} {\bibfnamefont {D.~S.}\ \bibnamefont {Parker}}, \bibinfo
  {author} {\bibfnamefont {F.}~\bibnamefont {Yang}}, \bibinfo {author}
  {\bibfnamefont {G.~D.}\ \bibnamefont {Samolyuk}}, \bibinfo {author}
  {\bibfnamefont {E.~M.}\ \bibnamefont {Clements}}, \bibinfo {author}
  {\bibfnamefont {A.}~\bibnamefont {Rajapitamahuni}}, \bibinfo {author}
  {\bibfnamefont {T.}~\bibnamefont {Yilmaz}}, \bibinfo {author} {\bibfnamefont
  {E.}~\bibnamefont {Vescovo}}, \bibinfo {author} {\bibfnamefont
  {J.}~\bibnamefont {Yan}}, \bibinfo {author} {\bibfnamefont {A.~F.}\
  \bibnamefont {May}},\ and\ \bibinfo {author} {\bibfnamefont {M.~A.}\
  \bibnamefont {McGuire}},\ }\bibfield  {title} {\bibinfo {title} {Evolution of
  highly anisotropic magnetism in the titanium-based {K}agome metals
  {L}n{T}i$_3${B}i$_4$ ({L}n: {L}a···{G}d$^{3+}$, {E}u$^{2+}$,
  {Y}b$^{2+}$)},\ }\href {https://doi.org/10.1021/acs.chemmater.3c02289}
  {\bibfield  {journal} {\bibinfo  {journal} {Chemistry of Materials}\ }\textbf
  {\bibinfo {volume} {35}},\ \bibinfo {pages} {9756} (\bibinfo {year}
  {2023})}\BibitemShut {NoStop}%
\bibitem [{SM()}]{SM}%
  \BibitemOpen
  \href@noop {} {}\bibinfo {note} {See the Supplemental Material following Fig.~\ref{fig4} for additional details on structural characterization, electrical
  transport, thickness-scaling analysis, and magnetic
  measurements.}\BibitemShut {Stop}%
\bibitem [{\citenamefont {Perdew}\ \emph {et~al.}(1996)\citenamefont {Perdew},
  \citenamefont {Burke},\ and\ \citenamefont {Ernzerhof}}]{PRL_GGA}%
  \BibitemOpen
  \bibfield  {author} {\bibinfo {author} {\bibfnamefont {J.~P.}\ \bibnamefont
  {Perdew}}, \bibinfo {author} {\bibfnamefont {K.}~\bibnamefont {Burke}},\ and\
  \bibinfo {author} {\bibfnamefont {M.}~\bibnamefont {Ernzerhof}},\ }\bibfield
  {title} {\bibinfo {title} {Generalized gradient approximation made simple},\
  }\href {https://doi.org/10.1103/PhysRevLett.77.3865} {\bibfield  {journal}
  {\bibinfo  {journal} {Phys. Rev. Lett.}\ }\textbf {\bibinfo {volume} {77}},\
  \bibinfo {pages} {3865} (\bibinfo {year} {1996})}\BibitemShut {NoStop}%
\bibitem [{\citenamefont {Kresse}\ and\ \citenamefont
  {Furthm\"uller}(1996)}]{PRB_AB}%
  \BibitemOpen
  \bibfield  {author} {\bibinfo {author} {\bibfnamefont {G.}~\bibnamefont
  {Kresse}}\ and\ \bibinfo {author} {\bibfnamefont {J.}~\bibnamefont
  {Furthm\"uller}},\ }\bibfield  {title} {\bibinfo {title} {Efficient iterative
  schemes for ab initio total-energy calculations using a plane-wave basis
  set},\ }\href {https://doi.org/10.1103/PhysRevB.54.11169} {\bibfield
  {journal} {\bibinfo  {journal} {Phys. Rev. B}\ }\textbf {\bibinfo {volume}
  {54}},\ \bibinfo {pages} {11169} (\bibinfo {year} {1996})}\BibitemShut
  {NoStop}%
\bibitem [{\citenamefont {Mostofi}\ \emph {et~al.}(2008)\citenamefont
  {Mostofi}, \citenamefont {Yates}, \citenamefont {Lee}, \citenamefont {Souza},
  \citenamefont {Vanderbilt},\ and\ \citenamefont {Marzari}}]{Wannier}%
  \BibitemOpen
  \bibfield  {author} {\bibinfo {author} {\bibfnamefont {A.~A.}\ \bibnamefont
  {Mostofi}}, \bibinfo {author} {\bibfnamefont {J.~R.}\ \bibnamefont {Yates}},
  \bibinfo {author} {\bibfnamefont {Y.-S.}\ \bibnamefont {Lee}}, \bibinfo
  {author} {\bibfnamefont {I.}~\bibnamefont {Souza}}, \bibinfo {author}
  {\bibfnamefont {D.}~\bibnamefont {Vanderbilt}},\ and\ \bibinfo {author}
  {\bibfnamefont {N.}~\bibnamefont {Marzari}},\ }\bibfield  {title} {\bibinfo
  {title} {wannier90: {A} tool for obtaining maximally-localised {W}annier
  functions},\ }\href
  {https://doi.org/https://doi.org/10.1016/j.cpc.2007.11.016} {\bibfield
  {journal} {\bibinfo  {journal} {Computer Physics Communications}\ }\textbf
  {\bibinfo {volume} {178}},\ \bibinfo {pages} {685} (\bibinfo {year}
  {2008})}\BibitemShut {NoStop}%
\end{thebibliography}
\end{document}